\documentclass[12pt,letterpaper]{article}
\usepackage[letterpaper,margin=1in,footskip=28pt]{geometry}
\usepackage{amsmath,amssymb,amstext,mathrsfs,bm}
\usepackage{graphicx,enumerate,natbib,url,multirow,float,xcolor,caption,tikz,subcaption,adjustbox,booktabs}
\usepackage[ruled,vlined]{algorithm2e}
\usepackage[T1]{fontenc}
\usepackage{times}
\definecolor{linkink}{HTML}{184863}
\usepackage[colorlinks=true,linkcolor=linkink,citecolor=linkink,urlcolor=linkink,bookmarksnumbered=true]{hyperref}
\hypersetup{pdfauthor={Qi Wang, Paul A. Parker, Robert Lund, Jonathan Woody, Michael Wehner},pdftitle={A Spatial-Temporal Study of Planetary Snow Presence Trends}}
\newcommand{\spacingset}[1]{\renewcommand{\baselinestretch}{#1}\selectfont}
\ifdefined\pdfminorversion\pdfminorversion=7\fi
\begin{document}
\begin{center}
{\fontsize{23}{27}\selectfont\bfseries A Spatial-Temporal Study of\\
Planetary Snow Presence Trends\par}
\vspace{14pt}
{\fontsize{12.7}{16}\selectfont
Qi Wang\textsuperscript{1}\quad
Paul A.~Parker\textsuperscript{2}\quad
Robert Lund\textsuperscript{2}\quad
Jonathan Woody\textsuperscript{3}\quad
Michael Wehner\textsuperscript{4}\par}
\vspace{7pt}
{\footnotesize
\textsuperscript{1}Department of Biostatistics and Bioinformatics, Emory University, Atlanta, GA 30322\\
\textsuperscript{2}Department of Statistics, University of California, Santa Cruz, Santa Cruz, CA 95064\\
\textsuperscript{3}Department of Mathematics and Statistics, Mississippi State University, Mississippi State, MS 39762\\
\textsuperscript{4}Applied Mathematics and Computational Research Division,\\
Lawrence Berkeley National Laboratory, Berkeley, CA 94720\par}
\medskip
{\small Correspondence to Qi Wang, \href{mailto:qi.wang2@emory.edu}{qi.wang2@emory.edu}\par}
\end{center}
\vspace{7pt}
\begin{center}\large\bfseries Abstract\end{center}
\begin{list}{}{\setlength{\leftmargin}{12pt}\setlength{\rightmargin}{12pt}\setlength{\topsep}{1pt}}
\item[]\spacingset{1.18}
This paper presents a statistically detailed spatial-temporal study of snow presence trends on Earth over the last fifty years. Weekly satellite-derived snow presence data were constructed for the Earth's land areas from 1972-2024, producing 1,618 individual land-based cells. The data were used to classify each cell as snow covered or snow absent. Only the presence/absence of snow is studied, not snow depths. A seasonal two-state Markov chain model with trend features is first developed to describe the snow presence time series in a fixed cell. The cells are then spatially linked with a weekly varying Besag-York-Molli\'e model to capture spatial dependence. Bayesian MCMC approaches are developed to estimate parameters and conduct inference; temperature, latitude, longitude, and elevation covariates are used to help explain trends. A location shift is allowed for a 1999 change in measuring technology. The results show that snow cover extent is declining in more cells than it is increasing, with annual losses in Europe and the Arctic being the most prominent. We find that early season snow coverage is increasing at some low and mid-latitudes, but is accompanied by earlier late season snow ablation nearly everywhere resulting in a spatially complicated pattern of changing snow cover extent.
\par\medskip
\noindent{\small\textit{Keywords:} Autocorrelation, Besag-York-Molli\'e model, Binary process, Markov chain, Seasonality.}
\end{list}
\medskip
\begin{center}
{\small Submitted to the \href{https://www.tandfonline.com/journals/uasa20}{\emph{Journal of the American Statistical Association}}.}
\end{center}

\spacingset{1.2}
\section{Introduction}
\label{sec:intro}
The Earth's snow cover is both a driver and indicator of our global climate \citep{portner2019ocean, rumpf2022white}. Snow influences the Earth's hydrological processes, serving as a water store that impacts agricultural, ecological, and economic interests \citep{siirila2021low, barnett2005potential}. Snow also affects the Earth's atmospheric processes; for example, melting snow consumes latent heat, reducing springtime temperatures in polar regions \citep{lawrence2010contribution}. Snow's high albedo reflects solar radiation, inducing thermal stability \citep{dery2007recent}. Snow cover reductions can increase solar radiation absorption in the soil, leading to an energy balance feedback loop \citep{thackeray2016snow, qu2014persistent}. Some authors conjecture that Arctic snow cover losses could cause large-scale carbon and methane gas releases \citep{miner2022permafrost}, further accelerating planetary warming. In short, understanding the spatial-temporal changes of the Earth's snow cover aids our understanding of climate change.

Hydrological studies frequently examine snow depths or snow water equivalents (SWEs), which quantify the water volume in the snowpack.  While studies of trends in snow depths or SWEs exist, they usually consider small regions \citep{jonas2009estimating, lee2020trend, Woody_etal_2009}. The all-important Arctic has sparsely distributed stations \citep{robinson1993global, kluver2016creation}, which impedes spatial trend knowledge.

Satellites take remotely sensed images that contain snow cover extent (SCE) information. Although these images do not measure snow depths, they indicate whether or not snow is present. This paper analyzes weekly snow cover presence/absence data extracted from such images taken in the Northern Hemisphere over 1,618 cells from 1972-2024. As the data are binary valued, temporally and spatially autocorrelated, highly seasonal, and have possible trends, modeling care is needed to make accurate inferences from the data. To handle these difficulties, a binary Markov chain model with trends and seasonal (periodic) dynamics for a single cell is first developed. Spatial dependence is subsequently injected by allowing cell parameters to fluctuate randomly via a Besag-York-Molli\'e (BYM) model with weekly (seasonal) features. Bayesian methods of estimation and uncertainty quantification are then developed.

Modeling the Earth's SCE is a challenge. Foremost, each cell reports binary data: snow is either absent or present at a fixed time and cell. Second, the observations are correlated in time, especially during mid-winter in the mid- and upper-latitudes.  In such cells, once snow is present, it is more likely to stay.  During dry or warm winters, current snow absence makes future snow absence more likely.  Third, snow cover is highly seasonal, with complete absence being normal during the summer in all but the most Arctic or alpine cells. Fourth, snow covers are spatially dependent. If snow is present in one cell, nearby cells become more likely to be snow covered. Fifth, geospatial covariates such as temperature, latitude, longitude, and elevation are available to help explain the data.  Finally, as our goal is to study trends in the data, our model will need to have trend components.

While a substantial literature on the spatial-temporal modeling of binary data exists, most approaches model the observations either via a latent Gaussian process \citep{banerjee2008gaussian, zhang2020}, or by pre-specifying a dependence structure in a space-time Markov random field \citep{zhu2005modeling, zheng2008markov}. We seek to identify where and when snow cover is changing, focusing on snow cover's appearance, persistence, and ablation. As such, we depart from the usual approach of modeling the binary observations directly, instead modeling transitions between bare ground and snow cover. Elaborating, a new spatial Markov model with weekly varying spatial aspects is developed from the single cell non-spatial model of \cite{jia2023trends}. By modeling transition probabilities, snow appearance and ablation are allowed to have different temporal trends, spatial structure, and links to covariates. Another methodological contribution of our approach lies with the construction of a BYM model with weekly features, extending stationary spatial models. Specifically, our model allows the spatial structure in many components, including the long-term trend, to change in magnitude by week. Our BYM model also allows the relative contribution of its structured and unstructured components to vary by cell.

On scientific fronts, this article contains the first detailed spatial-temporal study of global SCEs. Previous continental-scale SCE studies exist \citep{choi2010changing, liston2011changing, bormann2018estimating, jia2023trends}, but do not allow for spatial dependence. Previous snow trend analyses have often been crude: classically, snow trends were assessed by partitioning the record period into two equal-length periods and comparing the proportions of snow covered times during the two periods with a two-sample binomial proportions $z$-test \citep{Dyer_Mote_2006}. In such studies, no notion of a trend magnitude is given. Here, a temporal Markov model is developed for each cell with the aforementioned statistical features. Markov-based models for cryospheric processes have previously been used to describe snow depths, snow presences, and sea ice concentrations \citep{Woody_etal_2009, chen2004markov, jia2023trends}.

The rest of this paper proceeds as follows. Section \ref{sec:data} introduces our data and narrates the scientific objectives of the paper. Section \ref{sec:methods} describes the spatial-temporal model used to analyze our data and discusses covariates that can help explain trends. Section \ref{sec:results} presents our results and Section \ref{sec:discussion} gives concluding remarks. Appendices~\ref{app:derivation}--\ref{app:computation} give the sampling algorithms, convergence diagnostics, and computational details.

\section{The Data and Scientific Questions}
\label{sec:data}

The data analyzed here are the National Oceanic and Atmospheric Administration's (NOAA) \textit{NOAA climate data record of Northern Hemisphere (NH) snow cover extent (SCE) Version 1} \citep{robinson2012noaa}. The Rutgers University Global Snow Lab houses this and other snow data at \url{https://climate.rutgers.edu/snowcover}. The data contain weekly snow presences/absences in the Northern Hemisphere (NH). As little snow falls on Southern Hemispheric lands outside of Antarctica (which is perpetually snow covered and hence has no discernible SCE trend), our focus is on the NH. The observations span October 4, 1966 --- December 31, 2024. The individual cells were created by overlaying a $88 \times 88$ Cartesian grid over a polar stereographic projection of the NH. The setup produces 7,744 NH cells, 3,011 of which are deemed to be over land. The cells have a resolution of 190.4 km at latitude $60^\circ$N.

Prior to May 1999, climatologists visually inspected satellite images to determine snow cover. A major obstacle was cloud cover, which obscured the ground and impeded snow cover assessments. While the data are reported weekly, the assessment for each cell comes from the last cloud free day of the week. More specifically, climatologists hand drew weekly snow cover boundaries onto hemispheric paper charts. The Cartesian overlay was then used to assign snow cover in each cell; if a cell contained greater than 50\% snow cover (according to the hand drawn map), the cell SCE was assigned unity; otherwise, the cell SCE was set to zero.

After May of 1999, NOAA transitioned to the Interactive Multisensor Snow and Ice Mapping System (IMS) to assess snow presence. This measuring change moved to an automated algorithmic multi-sensor approach, incorporating microwave sensing instruments that can penetrate clouds. The assessments were made at a higher resolution of 24 km at latitude $60^\circ$ N. This change impacted assessments over complex mountainous terrain. There, hand-drawn snow cover lines often suggested snow cover in mountain valleys that were determined to be snow free by the IMS system. This caused some cells to have vastly different SCE dynamics before and after 1999. These problematic cells (approximately 70) were flagged in previous snow trend studies \citep{jia2023trends, estilow2015long, bormann2018estimating} and are omitted from our work here. For the remaining cells, we include a shift effect for observations from August 1999 onward.

\begin{figure}[htbp]
\centering
\includegraphics[width=1\linewidth]{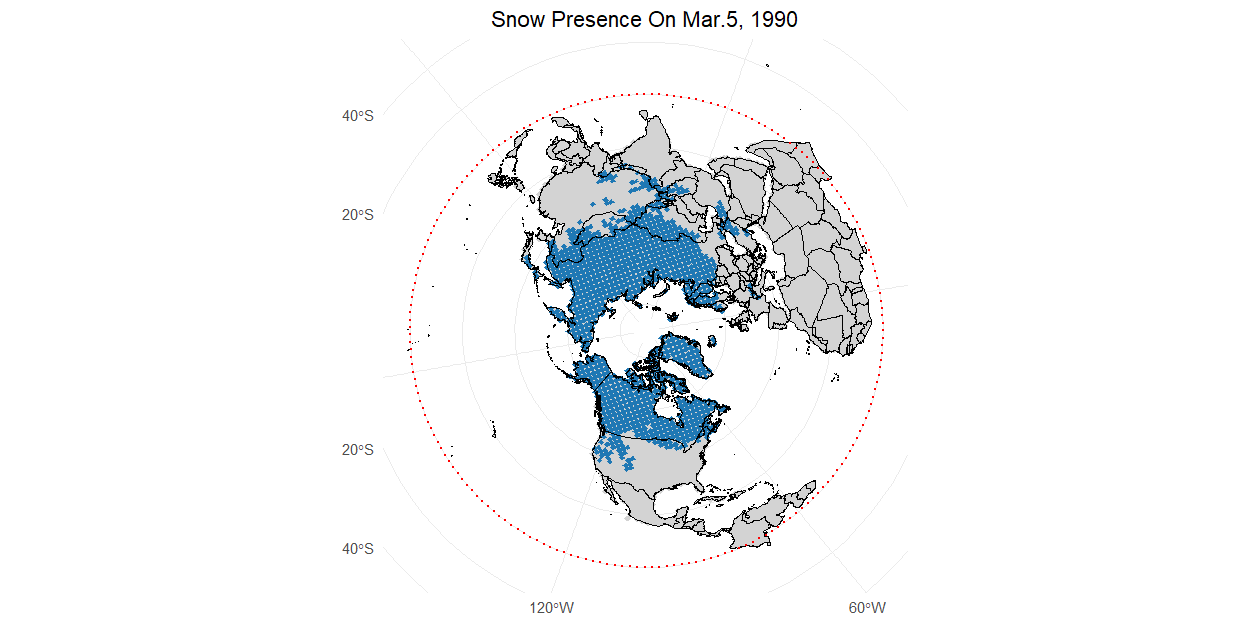}
\caption{Snow presences during the week of March 5-11, 1990. Snow covered areas are shaded blue.}
\label{fig:snowpresence}
\end{figure}

For data feel, Figure \ref{fig:snowpresence} displays snow presence observations during the week of March 5-11, 1990.

Many of the 3,011 NH land cells reside in the tropics or low-latitudes, where little to no snow falls and snow trends are not relevant. These cells are omitted from this study. Most cells in Greenland are perpetually snow covered and hence also have no appreciable trend (these cells are also omitted). Finally, as mentioned above, about 70 high mountain cells in the Himalayas, Rockies, and Alps have corrupted SCEs that are ``mismeasured" due to reflectance issues. These cells are also omitted from our study. See \cite{bormann2018estimating, estilow2015long}, \cite{jia2023trends} for more on these cells and other data features. These omissions leave 1,618 cells, all believed to have reasonable quality data \citep{bormann2018estimating}, where an SCE trend signal can be gauged (there is some debate about data quality in the Fall at the start of the snow season \citep{elias2025determining}). In the United States, our studied cells range southward to mid-latitude Texas.

Our methods use winter centered years (WCY). WCYs prevent one winter season from contributing data to two distinct Gregorian calendar years. Our definition of a WCY begins on August 1 of every year and contains observations during the next 364 days, stopping in late July of the following Gregorian year. Should a July 31st observation exist, this observation is omitted, and observations begin anew for the next WCY on August 1. In leap years, observations from July 30 are also omitted to account for the extra day. Of course, any July 30th and/or 31st SCE observations will be bare ground in all but the most alpine or Arctic cells. This cropping scheme induces a ``perfectly periodic series" with a period of $W=52$ weeks per year, losing minimal information from the data record.

Missing data occurs in the earlier part of the record; however, after 1972, the data are complete. Because of this, observations from the $52$-year period August 1, 1972 --- July 31, 2024 are analyzed here. Hence, $n=52 \times 52 =2,704$ binary observations exist for each cell.

The scientific questions we intend to resolve here are:
\begin{itemize}

\item{\textbf{Quantify Overall SCE Trends:}} We seek to quantify annual cell trends in the SCEs to assess planetary changes.

\item{\textbf{Identify Any Spatial Patterns in the SCE Trends:}} We aim to identify areas (say on a continental scale) showing a consistent SCE trend.

\item{\textbf{Identify Any SCE Trend Seasonality:}} We seek to gauge which seasons (Fall, Winter, Spring) are seeing the most prominent SCE trends.

\item{\textbf{Quantify the Effect of Covariates:}} We seek to investigate the effect of temperatures, longitude, latitude, and elevation on the estimated SCE cell trends.

\item{\textbf{Establish Statistical Methods for the Problem:}} We develop spatial-temporal methods for binary data capable of addressing the above issues.

\end{itemize}

\section{Methods}
\label{sec:methods}

In this section, a Markov model for the snow presence series in a fixed cell is first rehashed from \cite{jia2023trends}. This model is then extended to incorporate seasonally varying spatial dependence and covariates. Bayesian inference approaches are discussed.

\subsection{A Markov Temporal Model for a Single Cell}
\label{sec:temporal}

Our binary time series for a snow presence series $\{ X_t \}_{t=1}^n$ at a fixed cell has two states: snow is present (a unit state) or snow is absent (a zero state). One parsimonious model for such a series is a Markov chain on the states zero and unity. \cite{jia2023trends} develops a two-state Markov chain to model the dependence in $\{ X_t \}$, which we outline here. This two-state chain is governed by the time-varying transition probability matrix
\begin{equation}
\boldsymbol{P}(t) := \begin{bmatrix}
p_{0,0}(t) & p_{0,1}(t) \\
p_{1,0}(t) & p_{1,1}(t) \\
\end{bmatrix},
\label{eqn:trans_prob}
\end{equation}
where $p_{i,j}(t)=P(X_{t+1}=j\mid X_t=i)$ for $i,j\in\{0,1\}$ and $t=1,\ldots,n-1$. Thus $t$ indexes the source week. Each row of $\boldsymbol{P}(t)$ sums to one, so it suffices to model the two seasonal transition probabilities $p_{0,1}(t)$ and $p_{1,0}(t)$.

Let $\boldsymbol{\pi}(t)=(P[X_t=0],P[X_t=1])$. Starting from the observed state $x_1$, we set $\boldsymbol{\pi}(1)=(1-x_1,x_1)$ and obtain the marginal probabilities by the Markov property.
\[
\boldsymbol{\pi}(t)=\boldsymbol{\pi}(1)\prod_{m=1}^{t-1} \boldsymbol{P}(m).
\]

To model $p_{0,1}(t)$ and $p_{1,0}(t)$, a logistic link with a sinusoidal component for seasonality and a linear time trend is used:
\begin{eqnarray*}
\mbox{logit}(p_{0,1}(t)) &=&
    \beta_1 + \beta_2
    \cos \left(\frac{2\pi t}{W}\right)
     + \beta_3
    \sin \left(\frac{2\pi t}{W}\right)
     + \beta_4 z_t; \\
\mbox{logit}(p_{1,0}(t)) &=&
    \tilde{\beta}_1 + \tilde{\beta}_2
    \cos \left(\frac{2\pi t}{W}\right)
     + \tilde{\beta}_3
    \sin \left(\frac{2\pi t}{W}\right)
     + \tilde{\beta}_4 z_t,
\end{eqnarray*}
where $\mbox{logit}(x)=\ln(x/(1-x))$ and $W=52$. We use standardized time $z_t=(t-\bar t)/s_t$ for the linear trend. For a fit based on $n_f$ weeks, $\bar t=(n_f+1)/2$ and $s_t^2=n_f^{-1}\sum_{u=1}^{n_f}(u-\bar t)^2$. We retain these values for prediction. The seasonal terms use the original week index $t$. \cite{jia2023trends} shows that this model captures trends, seasonality, and temporal dependence in both snowy and largely snow-free series.

Denote the unknown cell parameters as $\boldsymbol{\beta} = (\beta_1, \beta_2, \beta_3, \beta_4)^\prime$ and $\boldsymbol{\tilde{\beta}}= (\tilde{\beta}_1, \tilde{\beta}_2, \tilde{\beta}_3, \tilde{\beta}_4)^\prime$. The eight parameters are bookkept in the vector $\boldsymbol{\Theta}:=(\boldsymbol{\beta}^\prime , \boldsymbol{\tilde{\beta}}^{\prime})^\prime$. Conditioning on the observed initial state gives the likelihood
\[
L(X_2,\ldots,X_n\mid X_1,\boldsymbol{\Theta})
= \prod_{t=1}^{n-1} P_{\boldsymbol{\Theta}}(X_{t+1}\mid X_t) = \prod_{t=1}^{n-1} p_{X_t,X_{t+1}}(t;\boldsymbol{\Theta}).
\]

\subsection{Spatial Aspects}
Our next task extends this model to include spatial effects. Two spatially adjacent cells are likely to exhibit similar snow presences. Our general tactic allows the Markov cell parameters to vary via a Gaussian-Markov spatial random field. Our notation uses $\boldsymbol{s}$ for the spatial location of the cell and $\{ X_t(\boldsymbol{s}) \}_{t=1}^n$ for the binary data at time $t$ and cell $\boldsymbol{s}$. The Markov model parameters at cell $\boldsymbol{s}$ are denoted by $\boldsymbol{\beta}(\boldsymbol{s})$ and $\boldsymbol{\tilde{\beta}}(\boldsymbol{s})$.

A useful framework for modeling gridded data is the conditional autoregressive (CAR) paradigm of \cite{besag_spatial_1974}. Assuming $S$ total cells in the spatial domain ${\cal S}$, a CAR prior distribution for a spatial effect vector $\bm{\delta}$ has the Gaussian form
\begin{equation}
\label{Jibo}
\bm{\delta} \sim \mbox{MVN}_S(\bm{0}, \tau^2(\bm{D}-\rho \bm{A})^{-1}),
\end{equation}
where $\mbox{MVN}_k(\boldsymbol{\mu},\boldsymbol{\Sigma})$ denotes a $k$-dimensional Gaussian distribution with mean $\boldsymbol{\mu}$ and covariance $\boldsymbol{\Sigma}$. The parameter $\rho$ controls spatial dependence and $\tau^2$ sets the variance scale. For the snow data, we project the cell centroids onto an azimuthal equidistant map centered at $90^\circ$N, $100^\circ$W. We set $A_{i,j}=1$ if $i\ne j$ and the Euclidean distance between the projected centroids is at most 220~km, and $A_{i,j}=0$ otherwise. The diagonal matrix $\bm{D}$ records the neighbor counts $D_{i,i}=\sum_{j=1}^S A_{i,j}$. Figure~\ref{fig:adjA} illustrates the adjacency matrix for a simple graph. The covariance in (\ref{Jibo}) requires $\bm{D}-\rho\bm{A}$ to be positive definite. At $\rho=1$, the intrinsic CAR (ICAR) prior has a singular precision matrix and is improper \citep{besag1995conditional}.

\begin{figure*}[htbp]
\centering\begin{adjustbox}{max width=\linewidth}
\centering
\usetikzlibrary{calc}
\begin{tikzpicture}[scale=1.1]

\begin{scope}[shift={(0,-2.25)},scale=2]

\node[circle,draw,minimum size=0.6cm] (1) at (0,2) {1};
\node[circle,draw,minimum size=0.6cm] (2) at (1,2) {2};
\node[circle,draw,minimum size=0.6cm] (3) at (2,2) {3};

\node[circle,draw,minimum size=0.6cm] (4) at (0,1) {4};
\node[circle,draw,minimum size=0.6cm] (5) at (1,1) {5};
\node[circle,draw,minimum size=0.6cm] (6) at (2,1) {6};

\node[circle,draw,minimum size=0.6cm] (7) at (0,0) {7};
\node[circle,draw,minimum size=0.6cm] (8) at (1,0) {8};
\node[circle,draw,minimum size=0.6cm] (9) at (2,0) {9};

\draw (1)--(2); \draw (2)--(3);
\draw (4)--(5); \draw (5)--(6);
\draw (7)--(8); \draw (8)--(9);

\draw (1)--(4); \draw (4)--(7);
\draw (2)--(5); \draw (5)--(8);
\draw (3)--(6); \draw (6)--(9);

\node at (1,-0.8) {\small (a) Spatial graph cells};

\end{scope}

\begin{scope}[shift={(9,0)}]

\node (m) {
$\renewcommand{\arraystretch}{0.7}
\setlength{\arraycolsep}{5pt}
\begin{pmatrix}
0&1&0&1&0&0&0&0&0\\
1&0&1&0&1&0&0&0&0\\
0&1&0&0&0&1&0&0&0\\
1&0&0&0&1&0&1&0&0\\
0&1&0&1&0&1&0&1&0\\
0&0&1&0&1&0&0&0&1\\
0&0&0&1&0&0&0&1&0\\
0&0&0&0&1&0&1&0&1\\
0&0&0&0&0&1&0&1&0
\end{pmatrix}$
};

\foreach \i in {1,...,9}{
\node[draw,circle,inner sep=1pt,scale=0.6]
at ($(m.north west)!{\i/10}!(m.north east)+(0,0.25)$) {\i};
}

\foreach \i in {1,...,9}{
\node[draw,circle,inner sep=1pt,scale=0.6]
at ($(m.north east) + (0.3, -0.61*\i + 0.15)$) {\i};
}

\node at (0,-3.8) {\small (b) Adjacency matrix entries};

\end{scope}

\end{tikzpicture}
\end{adjustbox}
\caption{Illustration of a spatial adjacency matrix ${\bf A}$ with $S=9$ cells. Circled indices show the cell number.}
\label{fig:adjA}
\end{figure*}

In cases with low to moderate spatial dependence, CAR models can be inefficient and misleading \citep{leroux_estimation_2000, wakefield_disease_2007}. It is often preferable to model spatial dependence using a combination of structured (spatial) and unstructured random effects. Following this, a natural and flexible alternative to CAR models is the Besag-York-Molli\'e (BYM) model \citep{besag1991bayesian}. The BYM model writes spatial effects as the sum $\bm{\delta} = \bm{\eta}_1 + \bm{\eta}_2$ in lieu of (\ref{Jibo}). Here, $\bm{\eta}_1$ follows an ICAR distribution and captures spatial dependence across cells, while the elements of $\bm{\eta}_2$ are independent and identically (IID) Gaussian distributed, capturing any unstructured heterogeneity in the spatial process.

\begin{figure}[htbp]
\centering

\begin{subfigure}{1\linewidth}
\centering        \includegraphics[width=\linewidth]{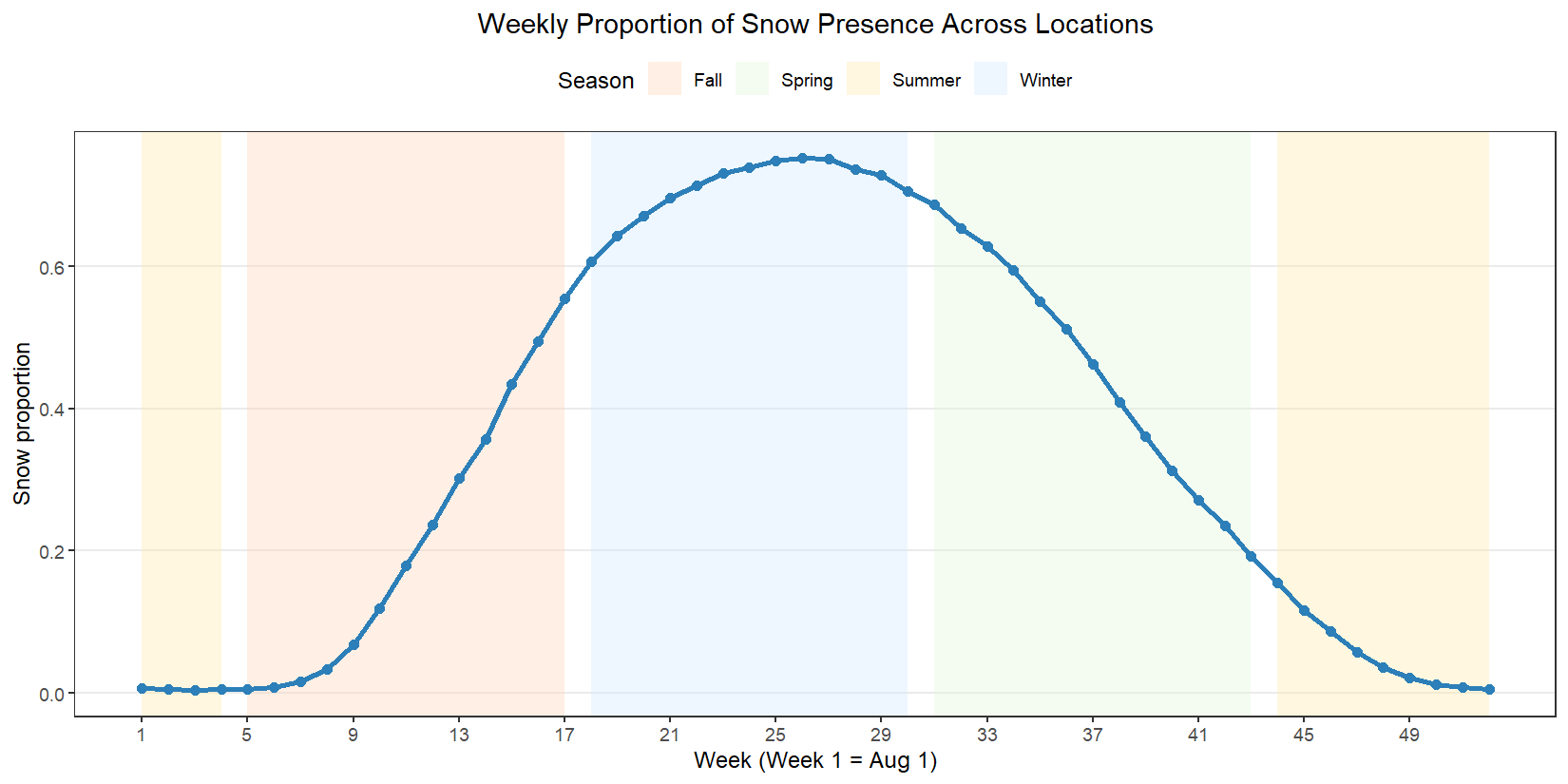}
\caption{Weekly proportions of snow cover over all cells and years.}
\label{fig:eda_snow_prop}
\end{subfigure}

\begin{subfigure}{1\linewidth}
\centering
\includegraphics[width=\linewidth]{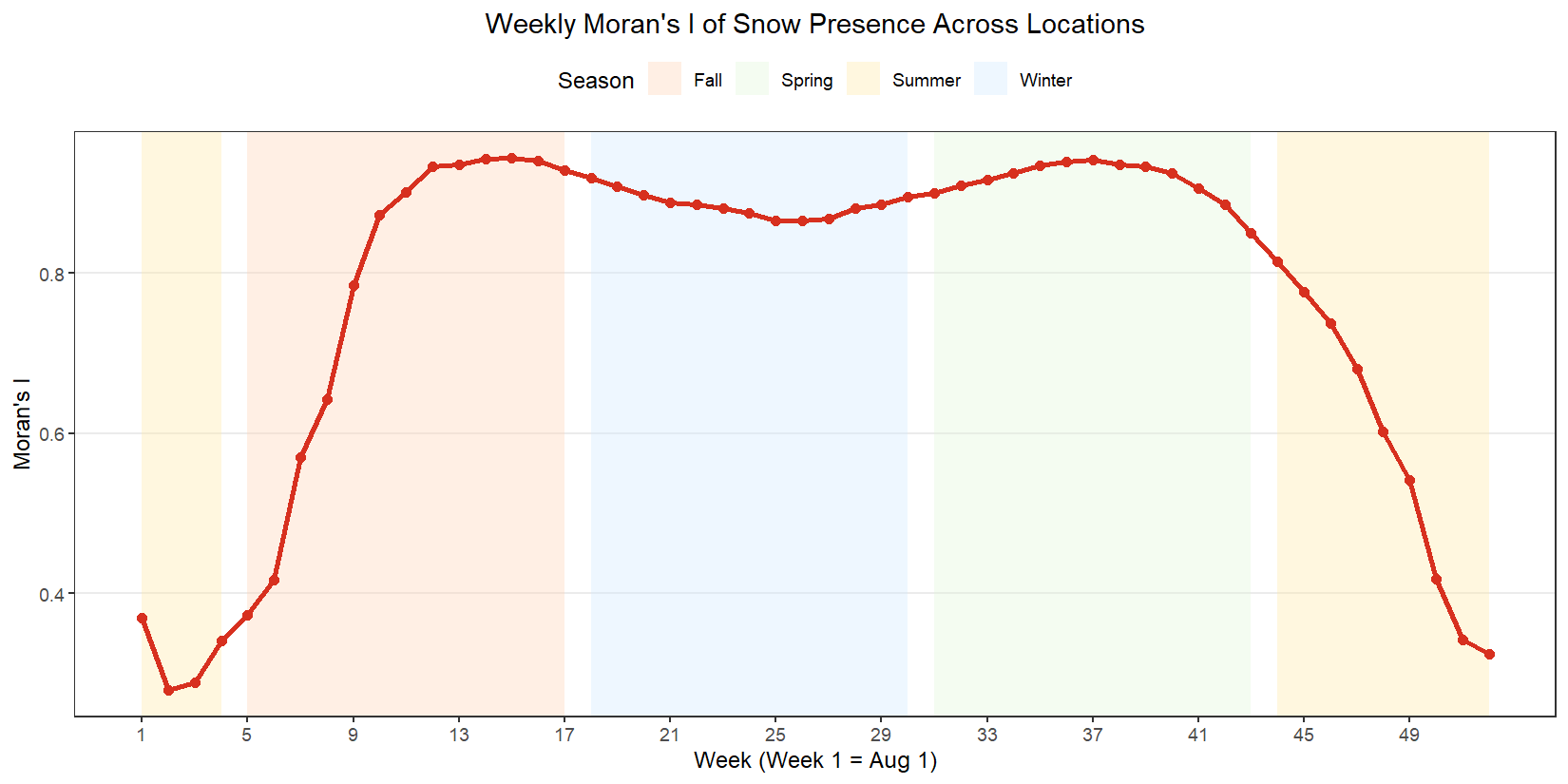}
\caption{Moran's $I$ statistic for snow cover proportions by week of year. Strong seasonality is apparent.}
\label{fig:eda_snow_moransI}
\end{subfigure}

\caption{Seasonal (weekly) snow presence patterns across the NH. Seasonality in the spatial dependence structure is evident.}
\label{fig:snow_eda}
\end{figure}

The spatial dependence in SCEs is also seasonal. During summer weeks, when nearly all cells are snow free, spatial correlations are virtually zero (and are substantially weaker than in Spring, Fall, or Winter). To empirically see this, the data were aggregated by WCY week at each cell. Specifically, for each week of year and cell, the proportion of snow cover was computed. These proportions and their spatial sample autocorrelations were assessed via Moran's $I$ statistic \citep{moran1950notes}. Figure~\ref{fig:snow_eda} displays these proportions (averaged over all cells) and their $I$ statistics. Larger $I$ values indicate stronger positive spatial autocorrelation (dependence). The seasonal structure in $I$ suggests higher spatial dependence from Autumn to Winter and lower spatial dependence in Spring. Mid-Winter $I$s show a slight dependence dip, suggesting a non-symmetric seasonal structure.

To inject seasonality into our spatial dependences, a set of weekly scaling parameters, denoted by ${\tau_{i,j}(w)}$, where $w \in \{1, \ldots, W=52 \}$, $i \in \{ 1, 2, 3, 4 \}$, and $j \in \{ 1, 2 \}$, were introduced. Let $\beta_i(\boldsymbol{s},w)$ denote the $i$th regression coefficient for cell $\boldsymbol{s}$ and week $w$. Our seasonal parametrization has the form
\[
\beta_i{(\boldsymbol{s},w)} = \eta_{i,1}(\boldsymbol{s})\tau_{i,1}(w) +
\eta_{i,2}(\boldsymbol{s})\tau_{i,2}(w), \quad i \in \{ 1, 2, 3, 4 \},
\]
where $\{ \eta_{i,1}(\boldsymbol{s}) \}_{\boldsymbol{s} \in \mathcal{S}}$ and $\{ \eta_{i,2}(\boldsymbol{s}) \}_{\boldsymbol{s} \in \mathcal{S}}$ follow the above ICAR and IID Gaussian structures. The scaling processes $\{ \tau_{i,1}(w) \}_{w=1}^{W}$ and $\{ \tau_{i,2}(w) \}_{w=1}^{W}$ are assumed independent zero mean Gaussian variates that are assumed independent from one and another. To ensure parameter identifiability, the prior variances of the ICAR and independent and IID components are fixed at unity, while the prior variance of $\tau_{i,j}(w)$ was set to $9.00$, which is vague on the data's original scale. An analogous decomposition is adopted for $\{ \tilde{\beta}_i(\boldsymbol{s},w) \}_{\boldsymbol{s} \in \mathcal{S}}$, with corresponding BYM parameters and temporal scaling parameters denoted by $\tilde{\eta}_{i,j}(\boldsymbol{s})$ and $\tilde{\tau}_{i,j}(w)$, respectively.

\subsection{The 1999 Measuring Shift}

Due to the aforementioned change in SCE measuring technology in the summer of 1999, our model allows for an intervention shift effect, denoted by $\beta_{\mbox{cp}}(\boldsymbol{s})$, and $\tilde{\beta}_{\mbox{cp}}(\boldsymbol{s})$, for cell $\boldsymbol{s}$, in the $p_{0,1}(t)$ and $p_{1,0}(t)$ transition probabilities. This shift begins at the first week of the winter-centered year beginning in August 1999, is allowed to change with the cell $\boldsymbol{s}$, but is not allowed to vary with the week of year.

\subsection{Covariates}

Four useful covariates exist to help explain the data: cell longitude, cell latitude, cell elevation, and a measure of cell temperature for each week. For longitude, latitude, and elevation, the covariate is constant in time and is taken at the cell's centroid. Cell longitude and latitude are listed in the dataset and cell elevation was extracted from online elevation calculators.

To capture continental-scale heterogeneity, longitude is incorporated through a region-specific construction. Let $\lambda(\boldsymbol{s})$ denote the longitude of cell $\boldsymbol{s}$. The NH spatial domain is partitioned into two broad regions based on longitude, corresponding roughly to North America and Eurasia. Specifically, cells with $\lambda(\boldsymbol{s}) < -30^\circ$W are assigned to the North American (NA) region, while those with $\lambda(\boldsymbol{s}) \ge -30^\circ$W are assigned to the Eurasian (EA) region. Based on this partition, two longitude covariates were constructed:
\[
\lambda_1(\boldsymbol{s}) =
\begin{cases}
\displaystyle \frac{\lambda(\boldsymbol{s}) - \mu_{\text{NA}}}{\sigma_{\text{NA}}}, & \text{if } \boldsymbol{s} \text{ is in NA}, \\
0, & \text{otherwise},
\end{cases}
\quad
\lambda_2(\boldsymbol{s}) =
\begin{cases}
\displaystyle \frac{\lambda(\boldsymbol{s}) - \mu_{\text{EA}}}{\sigma_{\text{EA}}}, & \text{if } \boldsymbol{s} \text{ is in Eurasia}, \\
0, & \text{otherwise},
\end{cases}
\]
where $\mu_{\text{NA}}, \sigma_{\text{NA}}$ and $\mu_{\text{EA}}, \sigma_{\text{EA}}$ denote the mean and standard deviation of longitudes in each continental region. This formulation allows for continental-specific longitudinal effects, enabling possible asymmetric behavior across continents that would be difficult to capture with a single global longitude covariate.

Near-surface air temperatures were obtained from the European Centre for Medium-Range Weather Forecasts' ERA5 reanalysis product via the Copernicus Climate Data Store \citep{era5}. Daily mean 2-meter air temperatures were extracted over our record period. To adapt the ERA5 temperature field to our cells, the spatial average of all temperatures within each cell was used. To accommodate weekly observations, a centered seven-day average of daily temperatures for each cell was constructed. We standardized weekly temperatures using the mean and standard deviation across all cells and weeks in the fitting period.

Let $\mathscr{L}(\boldsymbol{s})$ and $\mathscr{E}(\boldsymbol{s})$ denote standardized latitude and elevation. For each variable, we subtract its mean across all 1,618 cells and divide by its standard deviation across those cells. Let $\mathscr{T}(\boldsymbol{s},t)$ denote standardized temperature in source week $t$. The coefficient of $z_t$ in the snow onset model is
\[
\beta_4^*(\bm{s},t) = \beta_4(\bm{s},w_t) +
\gamma_1\lambda_1(\boldsymbol{s}) +
\gamma_2\lambda_2(\boldsymbol{s}) +
\gamma_3\mathscr{L}(\bm{s})+\gamma_4\mathscr{E}(\bm{s}) + \gamma_5\mathscr{T}(\bm{s},t).
\]
Here, $w_t \in \{ 1, \ldots, W=52 \}$ converts time $t$ into its week of year via
\[
w_t = t - W \left\lfloor \frac{t-1}{W} \right\rfloor.
\]
We define $\tilde{\beta}_4^*(\boldsymbol{s},t)$ analogously for snow ablation. The covariates enter both transition models through their interactions with $z_t$. Longitude, latitude, and elevation are fixed for each cell, whereas temperature varies by week.

\subsection{Priors}
The prior distributions for $\{ \eta_{i,1}(\boldsymbol{s}) \}_{\boldsymbol{s} \in \boldsymbol{\mathcal{S}}}$ are taken as multivariate normal with a zero mean and covariance matrix that follows the above ICAR structure with a unit variance. The $\{ \eta_{i,2}(\boldsymbol{s}) \}_{\boldsymbol{s} \in \boldsymbol{\mathcal{S}}}$ priors are IID Gaussian with zero mean and unit variance and are taken independent of $\{ \eta_{i,1}(\boldsymbol{s}) \}_{\boldsymbol{s} \in \boldsymbol{\mathcal{S}}}$. The temporal scaling parameters $\{\tau_{i,j}(w)\}_{w=1}^W$ are assumed mutually independent with $\tau_{i,j}(w) \sim \mbox{N}(0,9.00)$. The cell-specific changepoint shifts $\beta_{\mbox{cp}}(\boldsymbol{s})$ are assigned independent Gaussian priors with a zero mean and standard deviation of 3.00. When covariates are employed in the model, independent normal prior distributions with a zero mean and standard deviation of $3.00$ are used for all regression coefficients. These choices constitute vague priors on the logit scale and will simplify our sampling procedures below.

\subsection{Inference}
\label{sec:inference}
Let $\boldsymbol{\Theta}(\boldsymbol{s},t)$ denote our regression parameter vector at cell $\boldsymbol{s}$ and time $t$. This vector includes the BYM parameters, our weekly scaling parameters, and the global covariate effect parameters $\gamma_j$ for $j \in \{ 1, 2, 3, 4, 5 \}$. Our notation uses $\boldsymbol{\Theta}$ for all spatial-temporal model parameters, including any spatial-temporal and covariate parameters.

The joint distribution of the data, conditional on the first observation at each cell and all parameters, has the form
\[
L(\{ X_t(\boldsymbol{s}) \}_{\boldsymbol{s} \in {\cal S},~t>1} | \boldsymbol{\Theta}, \{ X_t(\boldsymbol{s}) \}_{\boldsymbol{s} \in {\cal S},t=1}) =
\prod_{\boldsymbol{s} \in {\cal S}} \prod_{t=1}^{n-1} P_{\boldsymbol{\Theta}}(X_{t+1}(\boldsymbol{s})|X_t(\boldsymbol{s})),
\]
which can be factored into
\begin{align}
L(\{ X_t(\boldsymbol{s}) \}_{\boldsymbol{s} \in {\cal S},~t>1} | \boldsymbol{\Theta}, \{ X_t(\boldsymbol{s}) \}_{\boldsymbol{s} \in {\cal S},t=1})
&= L_{0,0}(\{ X_t(\boldsymbol{s}) \}_{\boldsymbol{s} \in {\cal S},~t>1} | \boldsymbol{\Theta}, \{ X_t(\boldsymbol{s}) \}_{\boldsymbol{s} \in {\cal S},t=1}) \nonumber \\
&\times L_{0,1}(\{ X_t(\boldsymbol{s}) \}_{\boldsymbol{s} \in {\cal S},~t>1} | \boldsymbol{\Theta}, \{ X_t(\boldsymbol{s}) \}_{\boldsymbol{s} \in {\cal S},t=1})\nonumber \\
&\times L_{1,0}(\{ X_t(\boldsymbol{s}) \}_{\boldsymbol{s} \in {\cal S},~t>1} | \boldsymbol{\Theta}, \{ X_t(\boldsymbol{s}) \}_{\boldsymbol{s} \in {\cal S},t=1}) \nonumber \\
&\times L_{1,1}(\{ X_t(\boldsymbol{s}) \}_{\boldsymbol{s} \in {\cal S},~t>1} | \boldsymbol{\Theta}, \{ X_t(\boldsymbol{s}) \}_{\boldsymbol{s} \in {\cal S},t=1}) \nonumber
\end{align}
where
\[
L_{i,j}(\{ X_t(\boldsymbol{s}) \}_{\boldsymbol{s} \in {\cal S},~t>1} | \boldsymbol{\Theta}, \{ X_t(\boldsymbol{s}) \}_{\boldsymbol{s} \in {\cal S},t=1})= \prod_{\boldsymbol{s} \in {\cal S}} \prod_{t=1}^{n-1} p_{i,j}(\boldsymbol{s},t|\boldsymbol{\Theta}(\boldsymbol{s},t))^{\mathcal{I}_{[X_t(\boldsymbol{s}) = i~ \cap ~X_{t+1}(\boldsymbol{s}) = j]}},
\]
and $\mathcal{I}_{A}$ denotes an indicator of the event $A$. Our notation uses $\{ p_{i,j}(\boldsymbol{s},t \mid \boldsymbol{\Theta}(\boldsymbol{s},t)) \}_{i,j \in \{ 0,1 \}}$ for the one-step-ahead transition probabilities at cell $\boldsymbol{s}$ and time $t$ given the parameters in $\boldsymbol{\Theta}(\boldsymbol{s},t)$.

Our model, which has weekly-varying spatial dependence, covariates, and shifts in 1999, can be summarized as
\begin{align}
    \mbox{logit}(p_{0,1}(\boldsymbol{s},t)) &=
    \beta_1(\boldsymbol{s},w_t) +
    \beta_{\mbox{cp}}(\boldsymbol{s})\mathcal{I}_{[t \in {\cal R}]} +
    \beta_2(\boldsymbol{s},w_t)
    \cos \left(\frac{2\pi t}{W}\right)
     + \beta_3(\boldsymbol{s},w_t)
    \sin \left(\frac{2\pi t}{W}\right)   \nonumber \\
     & + z_t \left[ \beta_4(\bm{s},w_t) +
    \gamma_1\lambda_1(\boldsymbol{s}) +
    \gamma_2\lambda_2(\boldsymbol{s}) +
    \gamma_3\mathscr{L}(\bm{s})+\gamma_4\mathscr{E}(\bm{s}) + \gamma_5\mathscr{T}(\bm{s},t) \right], \nonumber \\
     \beta_i{(\boldsymbol{s},w_t)} &= \eta_{i,1}(\boldsymbol{s})\tau_{i,1}(w_t) +
\eta_{i,2}(\boldsymbol{s})\tau_{i,2}(w_t), \quad i \in \{ 1, 2, 3, 4 \}, \nonumber \\
    \gamma_k &\sim \mbox{N}(0,9.00), \quad k \in \{ 1,2,3,4,5 \}, \quad\beta_{\mbox{cp}}(s) \sim N(0,9.00),
\nonumber \\
    \{\eta_{i,1}(\boldsymbol{s})\}_{\boldsymbol{s} \in \mathcal{S}} &\sim \mbox{MVN}_{S}\big(\boldsymbol{0},(\bm{D}-\bm{A})^-\big), \quad \{\eta_{i,2}(\boldsymbol{s})\}_{\boldsymbol{s} \in \mathcal{S}} \sim \mbox{MVN}_{S}\big(\boldsymbol{0},\boldsymbol{I}_{S}\big), \nonumber \\
    \{\tau_{i,1}(w)\}_{w=1}^{W} &\sim \mbox{MVN}_{W}\big(\boldsymbol{0}, 9 \boldsymbol{I}_{W}  \big), \quad     \{\tau_{i,2}(w)\}_{w=1}^{W} \sim \mbox{MVN}_{W}\big(\boldsymbol{0},9 \boldsymbol{I}_{W} \big), \nonumber
\end{align}
where $\boldsymbol{I}_k$ denotes the $k$-dimensional identity matrix and ${\cal R}$ contains all times $t$ after the 1999 shift. The $p_{1,0}(\boldsymbol{s}, t)$ terms follow the same format with tilded parameters.

Our posterior inference is based on Gibbs sampling. Here, the full conditional posterior distributions of the regression coefficients $\{ \eta_{i,j}(\boldsymbol{s}) \}, \{ \tilde{\eta}_{i,j}(\boldsymbol{s}) \}, \{ \tau_{i,j}(w) \}$, and $\{ \tilde{\tau}_{i,j}(w) \}$ need to be identified. Some computational simplifications can be made when sampling from the full conditional distribution of the regression coefficients.

The factors $L_{0,0}$ and $L_{0,1}$ depend only on the non-tilded parameters, and $L_{1,0}$ and $L_{1,1}$ depend only on the tilded parameters. We can therefore analyze the two sets of parameters separately.

To make posterior sampling more efficient, P\'olya-Gamma augmentation \citep{polson2013bayesian} was used. Appendices~\ref{app:derivation} and~\ref{app:sampler} describe the Gibbs sampler. Appendix~\ref{app:computation} gives details of the Python implementation.

\section{Results}
\label{sec:results}

This section presents results for three types of model fits. In the first model type (IND), data from the cells are assumed spatially independent and covariates are not considered. Our second model (BYM) adopts a BYM prior distribution for spatial dependence, but again eschews covariates. The third model (BYM+) adds longitude, latitude, elevation, and temperatures as covariates to the BYM model. We fit all three models using the Gibbs sampler. Appendix~\ref{app:diagnostics} reports the MCMC settings and convergence diagnostics.

Our inferential objective lies with SCE trends. A linear change rate for the week $w \in \{ 1, \ldots, W \}$ series at cell $\boldsymbol{s}$ over the entire $d=52$-year data record is
\[
R_w(\boldsymbol{s}):=
\frac{E[X_{(d-1)W+w}(\boldsymbol{s})] - E[X_{w}(\boldsymbol{s})]}{d-1}=
\frac{P[X_{(d-1)W+w}(\boldsymbol{s})=1] - P[X_{w}(\boldsymbol{s})=1]}{d-1}.
\]
The year-to-year changes in snow cover probability for week $w$ telescope when summed over the record. Thus $R_w(\boldsymbol{s})$ is their average, even when the probability changes nonlinearly over time. The change in snow cover probability from the first year to the last is $(d-1)R_w(\boldsymbol{s})=51R_w(\boldsymbol{s})$.

An annualized (over all weeks in a year) trend estimate is
\[
R_{\rm annual}(\boldsymbol{s}):=\sum_{w=1}^W R_w(\boldsymbol{s}).
\]
For each posterior draw we sum the 52 weekly rates. We report the posterior median of $R_{\rm annual}(\boldsymbol{s})$ for each cell.

\subsection{Global Trends}

\begin{figure}[htbp]
\centering
\includegraphics[width=\linewidth]{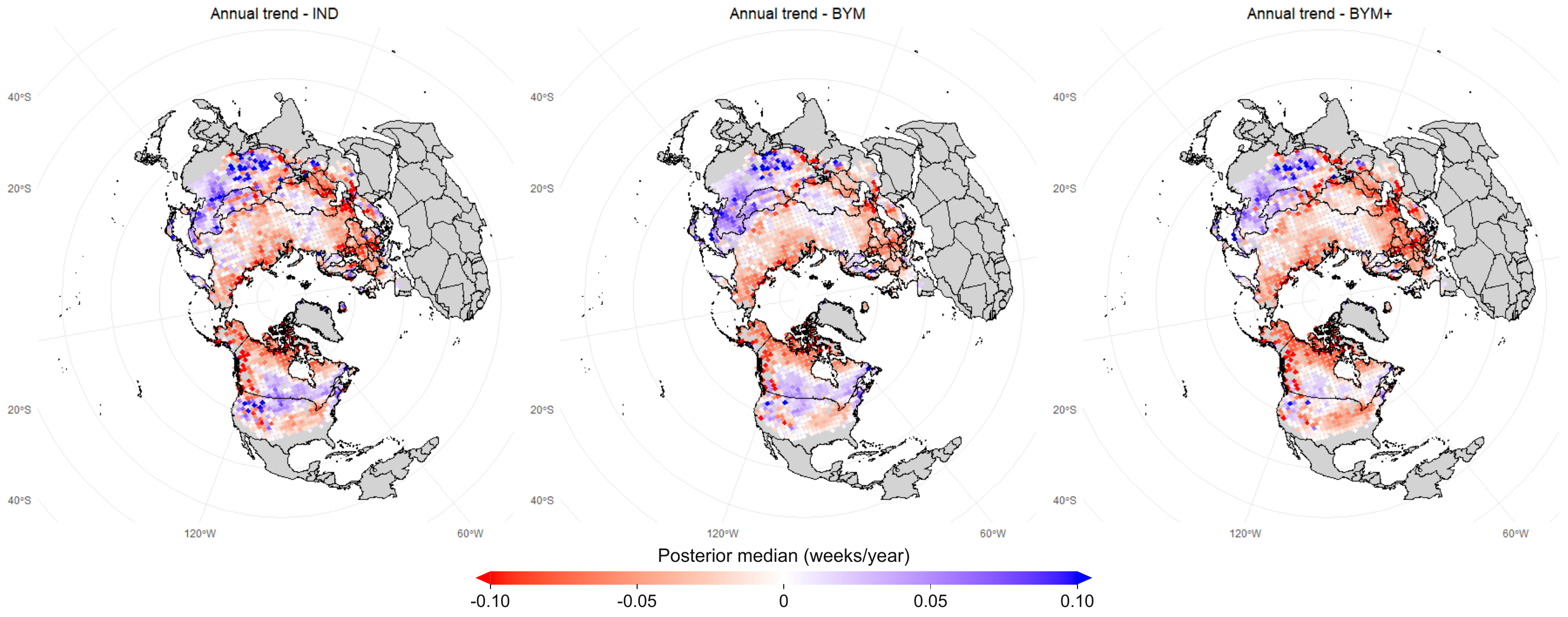}
\caption{Posterior medians of $R_{\rm annual}(\boldsymbol{s})$ for IND, BYM, and BYM+. Red indicates a decrease in snow cover and blue an increase. The color scale saturates at $-0.10$ and $0.10$ weeks per year.}
\label{fig:Debra}
\end{figure}

Figure \ref{fig:Debra} shows estimates of $R_{\rm annual}$ for all three models and reveals a complex spatial distribution of annual SCE trends. Widespread SCE decreases are found at the high latitudes in both continents and in most of Western Europe as might be expected with warming winter temperatures. However, substantial increases are found near the US/Canada border, and throughout China extending into Japan. As discussed further below, the seasonal behavior of these trends is also complex.

Table \ref{tab:model_summary} summarizes our estimated annual trends for all 1,618 cells. The table reports the mean and median of the cell-specific posterior medians for each model. The estimated proportions of cells with increasing annual trends are 36.77\% under IND, 41.35\% under BYM, and 31.46\% under BYM+. Hence, overall, the cells are experiencing declining snow cover. The mean trend across all cells for the BYM model is approximately -$0.0103$ weeks per year. The other two model fits suggest even heavier SCE declines, with the preferred BYM+ model indicating a trend of roughly -$0.0213$ weeks per year.

In Table~\ref{tab:model_summary}, 237, 229, and 150 cells have significantly positive trends ($95\%$ credible interval lower bounds exceeding zero) under the IND, BYM, and BYM+ models, respectively; 591, 450, and 619 cells have significantly negative trends (95\% credible intervals lying entirely below zero). These credible intervals are constructed from a joint hierarchical model and are not the result of independent frequentist tests. As such, we do not adjust for multiple comparisons. Nevertheless, as a simple benchmark comparison, if 1,618 independent tests were conducted at the 5\% level, roughly 40 false positives are expected in each trend direction. These trends suggest overall declining SCEs: the large number of cells whose 95\% credible intervals exclude zero in each direction provide strong evidence that the observed patterns reflect a signal.

\begin{table}[htbp]
\spacingset{1.12}\small\setlength{\tabcolsep}{5pt}
\centering
\begingroup
\begin{adjustbox}{max width=\linewidth}
\begin{tabular}{c|cc|cc|cc}
\hline
\multirow{2}{*}{Model} & \multicolumn{2}{c|}{Increase} & \multicolumn{2}{c|}{Decrease} & \multicolumn{2}{c}{Trend magnitude} \\
\cline{2-7}
& Count ($N_{\mathrm{sig}}$) & 95\% CrI & Count ($N_{\mathrm{sig}}$) & 95\% CrI & Mean & Median \\
\hline
IND & 595 (237) & [574, 617] & 1023 (591) & [1001, 1044] & -0.0156 & -0.0133 \\
\hline
BYM & 669 (229) & [631, 699] & 949 (450) & [919, 987] & -0.0103 & -0.0073 \\
\hline
BYM+ & 509 (150) & [482, 537] & 1109 (619) & [1081, 1136] & -0.0213 & -0.0164 \\
\hline
\end{tabular}
\end{adjustbox}
\caption{Summary statistics for $R_{\mathrm{annual}}(\boldsymbol{s})$ over all 1,618 cells. The increase and decrease columns report the posterior medians of the numbers of cells with positive and negative annual trends, respectively, counted at each posterior draw. The number in parentheses, $N_{\mathrm{sig}}$, counts the number of cells whose 95\% credible interval lies entirely above (or below) zero, respectively. The bracketed intervals are 95\% posterior credible intervals for the total number of cells with positive or negative annual trends, calculated using the empirical 2.5th and 97.5th percentiles of the corresponding counts across posterior draws. The mean and median columns summarize the posterior median trends over all cells and have units of weeks per year.}
\label{tab:model_summary}
\endgroup
\end{table}

Table \ref{tab:nocp} shows the results of refitting all three models without the 1999 shift terms. Comparing Tables \ref{tab:model_summary} and \ref{tab:nocp}, each model gives a larger estimated number of cells with declining snow cover when the shift terms are included. For BYM+, the estimated count rises from 1,047 to 1,109. The remaining analyses use the models with the shift terms. Subsection \ref{Debra2} examines the two transitions separately.

\begin{table}[htbp]
\spacingset{1.12}\small\setlength{\tabcolsep}{5pt}
\centering
\begingroup
\begin{adjustbox}{max width=\linewidth}
\begin{tabular}{c|cc|cc|cc}
\hline
\multirow{2}{*}{Model} & \multicolumn{2}{c|}{Increase} & \multicolumn{2}{c|}{Decrease} & \multicolumn{2}{c}{Trend magnitude} \\
\cline{2-7}
& Count ($N_{\mathrm{sig}}$) & 95\% CrI & Count ($N_{\mathrm{sig}}$) & 95\% CrI & Mean & Median \\
\hline
IND & 678 (335) & [658, 698] & 940 (558) & [920, 960] & -0.0097 & -0.0090 \\
\hline
BYM & 695 (320) & [669, 721] & 923 (481) & [897, 949] & -0.0070 & -0.0059 \\
\hline
BYM+ & 571 (202) & [544, 598] & 1047 (523) & [1020, 1074] & -0.0158 & -0.0130 \\
\hline
\end{tabular}
\end{adjustbox}
\caption{Summary statistics for $R_{\mathrm{annual}}(\boldsymbol{s})$ over all 1,618 cells for the models fitted without the 1999 changepoint shift components. Counts are posterior medians of the draw-level totals of positive or negative cell trends; bracketed intervals are their empirical 95\% credible intervals. The number in parentheses, $N_{\mathrm{sig}}$, counts cells whose individual 95\% credible intervals lie entirely above or below zero, respectively. Mean and Median summarize the cell-specific posterior median trends over all cells, in weeks per year. The summaries use 3,340 posterior draws per model, retaining every 15th saved draw from each of 10 chains.}
\label{tab:nocp}
\endgroup
\end{table}

To compare the fit of the three models, we use the Deviance Information Criterion (DIC) and the Watanabe--Akaike Information Criterion (WAIC). Table \ref{tab:IC} lists scores from these criteria. Both DIC and WAIC strongly favor including spatial dependence over the independent model. Adding covariates further improves model fit, although the improvement in the WAIC score is considerably smaller than that obtained by introducing spatial dependence.

\begin{table}[htbp]
\spacingset{1.12}\small\setlength{\tabcolsep}{5pt}
\centering
\begin{adjustbox}{max width=\linewidth}
\begin{tabular}{lcc}
\toprule
 & \multicolumn{2}{c}{Model selection criteria} \\
\cmidrule(lr){2-3}
Model & DIC & WAIC \\
\midrule
IND        & 1275204.80 (22.00) & 1276484.20 (25.50) \\
BYM             & 1208087.34 (150.85) & 1237380.53 (48.19) \\
BYM+ & \textbf{1185966.69} (171.01) & \textbf{1235724.39} (53.46) \\
\bottomrule
\end{tabular}
\end{adjustbox}
\caption{DIC and WAIC model fit scores computed from the pooled posterior samples. Parentheses report between-chain sample standard deviations of the criteria computed separately for each of 10 MCMC chains (334 retained draws per chain). Smaller values suggest a better fit.}
\label{tab:IC}
\end{table}

\begin{figure}[htbp]
\centering
\includegraphics[width=1\linewidth]{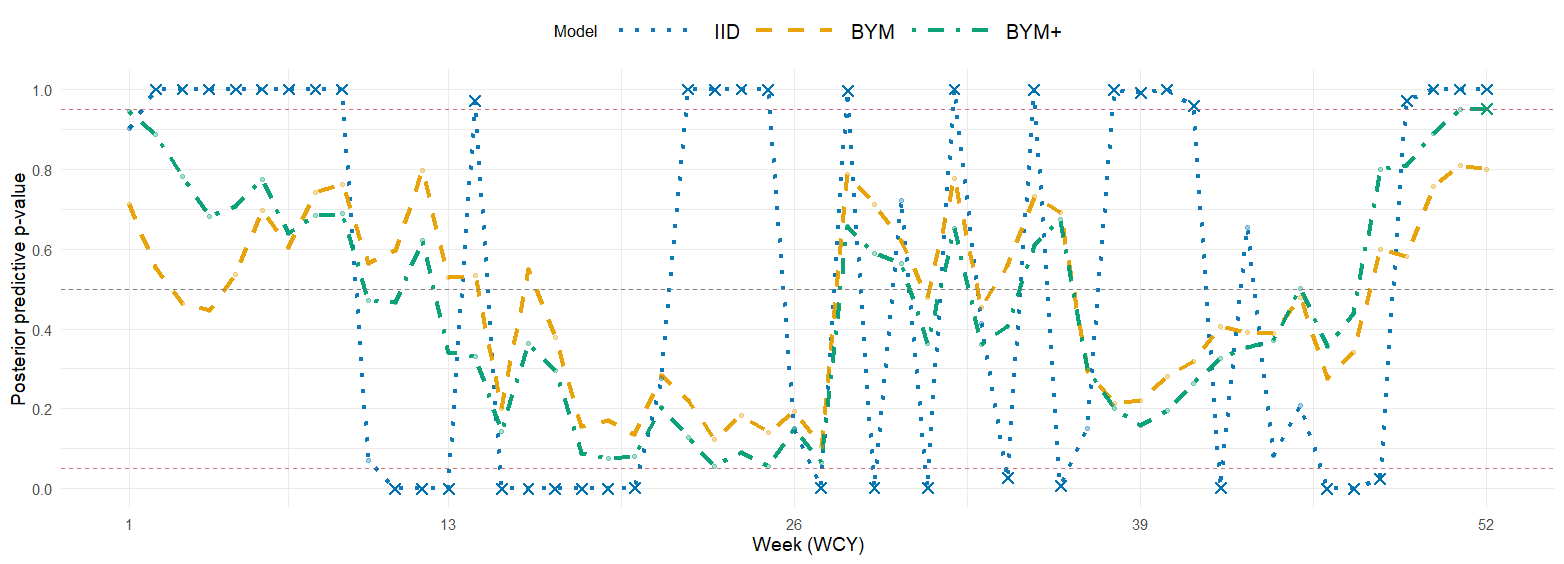}
\caption{Weekly posterior predictive $p$-values for the proportion of snow covered cells for our three model fits. Values close to zero or unity suggest a poor model fit. The IID model fit is the worst.}
\label{fig:ppc_weekly_prop}
\end{figure}

To assess the overall goodness of fit of our three model fits, some posterior predictive checks were conducted. Specifically, for each posterior draw, a dataset was simulated from the parameters of the draw and the weekly proportion of observations with snow cover over all cells and years in the study was computed. These were compared with the observed SCE proportions in the data to obtain posterior predictive $p$-values for each week, which are shown in Figure \ref{fig:ppc_weekly_prop}. The BYM and BYM+ models have better predictive performance than the IID model, which is poor in many weeks. The BYM+ model fits reasonably well in most weeks, with late winter perhaps being the worst.

To supplement the in-sample posterior predictive checks, the temporal out-of-sample predictive performance of the three models was assessed. The 52-year record was divided into a 43-year training period and a 9-year hold-out period to be forecasted from the training period. Each model was refitted using observations from August 1972-July 2015 only. The August 2015-July 2024 SCEs were then forecasted from these fits as follows.

We extrapolated both transition probabilities for each cell. BYM+ used the observed temperature in each source week, standardized with the training-period mean and standard deviation. We also retained the training-period scaling of time. Longitude, latitude, and elevation were fixed throughout.

The forecasted $p_{0,1}$ and $p_{1,0}$ probabilities were next used to compute marginal probabilities of snow cover during every week in the forecasting period; specifically, an estimate of $P[ X_t(\boldsymbol{s})=1]$ was computed from the Markov chain model for every cell and forecasting time of interest. This marginal probability uses the last week in July 2015's snow cover as the starting state of the chain.

Predictive performance was assessed jointly over all cells and all 468 held-out weeks via three common Bernoulli criteria:
\begin{itemize}

\item Mean squared errors (MSE):
\[
\mbox{MSE} =
\frac{1}{468 S}
\sum_{\boldsymbol{s}\in{\cal S}} \sum_{t \in {\cal F} }
\left[
P_{\boldsymbol{\Theta}}[X_t(\boldsymbol{s})=1]- X_t(\boldsymbol{s})
\right]^2,
\]
where ${\cal F}$ is the set of all forecasted times.
\item Log loss:
\[
\begin{aligned}\mbox{Log loss} &=
-\frac{1}{468 S}
\sum_{\boldsymbol{s}\in{\cal S}}\sum_{t \in {\cal F}}
\Big\{
X_t(\boldsymbol{s})
\ln (P_{\boldsymbol{\Theta}}[X_t(\boldsymbol{s})=1])\\ &\qquad\qquad\qquad {}+
[1-X_t(\boldsymbol{s})]
\ln \left( 1-P_{\boldsymbol{\Theta}}[X_t(\boldsymbol{s})=1] \right)
\Big\}.\end{aligned}
\]

\item Accuracy:
\[
\widehat{X}_t(\boldsymbol{s})
=
\mathcal{I}_{\left[
P_{\boldsymbol{\Theta}}[X_t(\boldsymbol{s})=1]
\geq 1/2
\right]}.
\]
\[
\mbox{Accuracy}
=
\frac{1}{468 S}
\sum_{\boldsymbol{s}\in{\cal S}}
\sum_{ t \in {\cal F} }
\mathcal{I}_{\left[
\widehat{X}_t(\boldsymbol{s})
=
X_t(\boldsymbol{s})
\right]};
\]
here, $\hat{X}_t(\boldsymbol{s})$ denotes our predicted snow cover at time $t$ and cell $\boldsymbol{s}$.

\end{itemize}

We computed each criterion for every retained MCMC draw. Table \ref{tab:holdout_prediction_performance} reports the posterior medians of the above scores. Both spatial models outperform the independent model across all criteria. The BYM+ model has the best posterior median over all criteria, suggesting that  spatial aspects and our covariates are preferably included.

\begin{table}[htbp]
\spacingset{1.12}\small\setlength{\tabcolsep}{5pt}
\centering
\begin{adjustbox}{max width=\linewidth}
\begin{tabular}{lrrrr}
\hline
Model & MSE & Log loss  & Accuracy \\
\hline
IND  & 0.0532          & 0.1712          & 0.9249          \\
BYM  & 0.0494          & 0.1588          & 0.9303          \\
BYM+ & \textbf{0.0490} & \textbf{0.1577} & \textbf{0.9311} \\
\hline
\end{tabular}
\end{adjustbox}
\caption{Predictive performances of the three models over the forecasting period from August 2015 - July 2024. Entries are posterior medians of draw-level scores. Lower MSE and log loss indicate better performance, while larger accuracy scores are preferable. Bolded values indicate the best performance.}
\label{tab:holdout_prediction_performance}
\end{table}

\subsection{Continental Scale Trends}

Some continents exhibit definitive SCE trends.  Table \ref{tab:trend_cp_continents} shows annual SCE trends aggregated by continent (North America, Europe, and Asia) and the Arctic. Our operative definition of the Arctic is any cell whose centroid's latitude lies above the Arctic Circle at 66.56 degrees North. Our boundary for Europe and Asia is placed at the Ural Mountains in Russia. Here, Turkey is included in Asia and Greenland in Europe.

The results show that Europe is experiencing substantial SCE losses, with a mean cell loss of -0.0228 weeks of snow cover per year (the BYM model). This is approximately 2.2 times the average global cell trend loss. More severe are Arctic SCE losses.  Here, the mean trend is -0.0601 weeks per year for the BYM model, which is about 5.8 times the average global cell loss. Here, declining SCE cells outnumber advancing SCE cells by a ratio of about 17 to one. While all continents are showing mean SCE losses, Asia is faring the best.

\begin{table}[htbp]
\spacingset{1.12}\small\setlength{\tabcolsep}{5pt}
\centering
\begingroup
\begin{adjustbox}{max width=\linewidth}
\begin{tabular}{ll|cc|cc|cc}
\hline
\multirow{2}{*}{Continent} & \multirow{2}{*}{Model} & \multicolumn{2}{c|}{Increase} & \multicolumn{2}{c|}{Decrease} & \multicolumn{2}{c}{Trend magnitude} \\
\cline{3-8}
& & Count ($N_{\mathrm{sig}}$) & 95\% CrI & Count ($N_{\mathrm{sig}}$) & 95\% CrI & Mean & Median \\
\hline
\multirow{3}{*}{North America} & IND & 189 (86) & [178, 201] & 322 (195) & [310, 333] & -0.0182 & -0.0147 \\
 & BYM & 207 (44) & [178, 223] & 304 (156) & [288, 333] & -0.0153 & -0.0078 \\
 & BYM+ & 138 (15) & [121, 154] & 373 (209) & [357, 390] & -0.0286 & -0.0205 \\
\hline
\multirow{3}{*}{Europe} & IND & 61 (15) & [52, 69] & 205 (125) & [197, 214] & -0.0321 & -0.0327 \\
 & BYM & 73 (9) & [62, 85] & 193 (77) & [181, 204] & -0.0228 & -0.0232 \\
 & BYM+ & 50 (5) & [40, 60] & 216 (141) & [206, 226] & -0.0363 & -0.0348 \\
\hline
\multirow{3}{*}{Asia} & IND & 345 (136) & [329, 361] & 496 (271) & [480, 512] & -0.0088 & -0.0082 \\
 & BYM & 390 (176) & [372, 408] & 451 (217) & [433, 469] & -0.0033 & -0.0034 \\
 & BYM+ & 322 (130) & [304, 340] & 519 (269) & [501, 537] & -0.0121 & -0.0104 \\
\hline
\multirow{3}{*}{Arctic} & IND & 14 (4) & [10, 18] & 132 (114) & [128, 136] & -0.0582 & -0.0611 \\
 & BYM & 8 (2) & [4, 12] & 138 (119) & [134, 142] & -0.0601 & -0.0614 \\
 & BYM+ & 8 (2) & [5, 12] & 138 (120) & [134, 141] & -0.0623 & -0.0660 \\
\hline
\end{tabular}
\end{adjustbox}
\caption{Continental and Arctic annual trend summaries. North America, Europe, Asia, and the Arctic contain 511, 266, 841, and 146 cells, respectively. The format of this table is the same as that in Table \ref{tab:model_summary}.}
\label{tab:trend_cp_continents}
\endgroup
\end{table}

\subsection{Station Level Trends}

For insight into the station level implications of the model fits, the BYM+ fit at ten cells was examined: Novosibirsk, Russia; Dandong, China; Winnipeg, Manitoba, Canada; Minneapolis, Minnesota, United States; Obihiro, Japan; Quebec City, Quebec, Canada; Innsbruck, Austria; Fairbanks, Alaska, United States; John Day, Oregon, United States; and Taos, New Mexico, United States. Some of these cells were selected to represent the regions mentioned above. In particular, Innsbruck lies in the heart of Europe, which is experiencing extensive SCE losses. While Fairbanks, Alaska is slightly south of the Arctic Circle and is hence not included in the Arctic summaries above, it also lies in a region of noted SCE losses. John Day, Oregon and Taos, New Mexico were selected to illustrate cells with particular changepoint features.

\begin{figure}[htbp]
\centering
\includegraphics[width=1\linewidth]{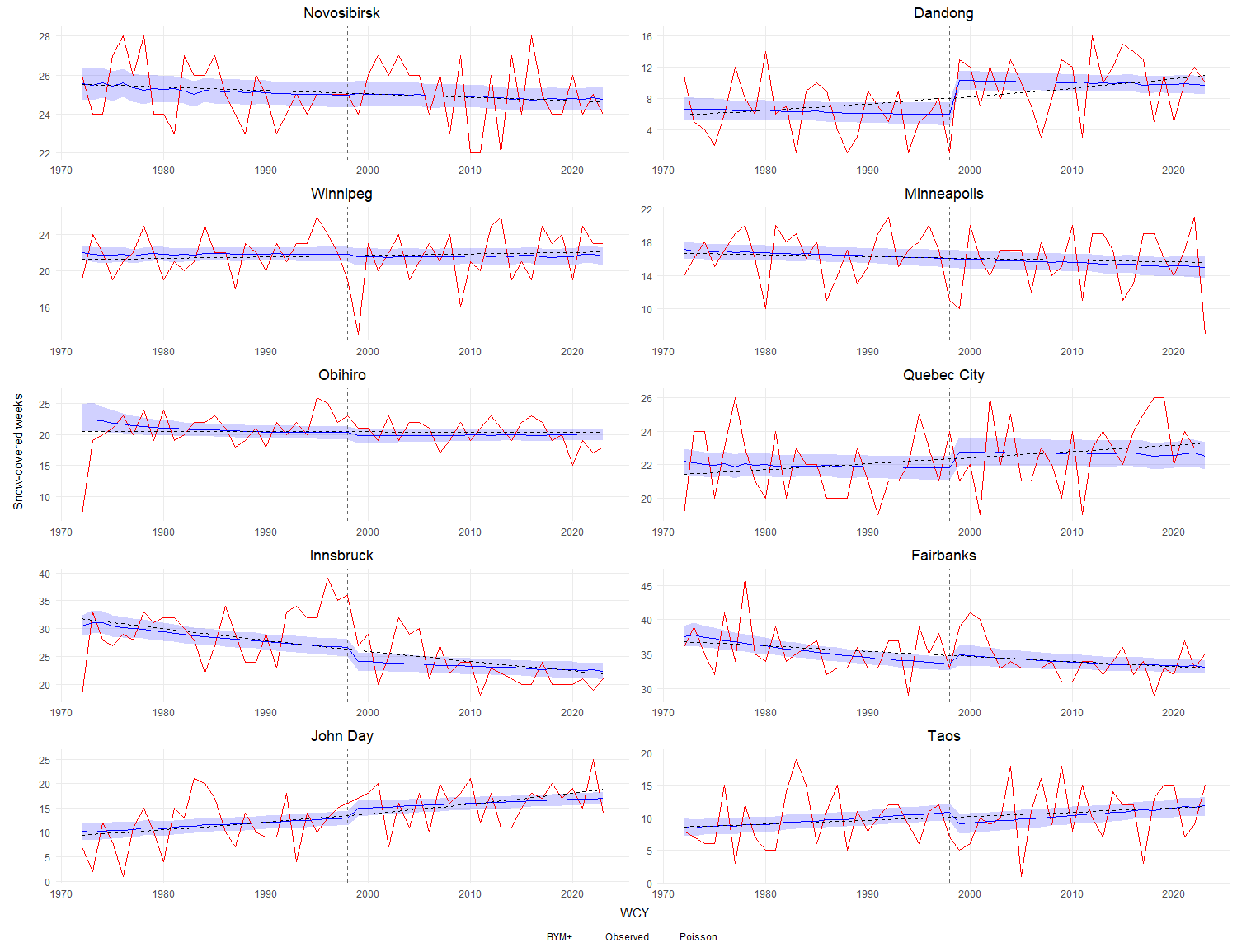}
\caption{Annual number of snow covered weeks at ten selected cells. Panels show, from left to right and top to bottom, Novosibirsk, Russia; Dandong, China; Winnipeg, Canada; Minneapolis, United States; Obihiro, Japan; Quebec City, Canada; Innsbruck, Austria; Fairbanks, Alaska; John Day, Oregon; and Taos, New Mexico. Blue lines show posterior means of the expected annual counts under the BYM+ model, with pointwise 95\% credible intervals shaded. Red lines show observed annual counts, and dashed black lines show fitted Poisson regression trends. Vertical gray dashed lines are placed at WCY 1998, immediately before the first changepoint affected annual period, WCY 1999 (August 1999 - July 2000).}
\label{fig:cases}
\end{figure}

Figure \ref{fig:cases} plots the observed number of snow covered weeks in each WCY at our ten cells. For year $k$, these are defined by
\[
S_k(\boldsymbol{s})
=
\sum_{w=1}^{52}
1_{\left[X_{(k-1)W+w}(\boldsymbol{s})=1\right]}.
\]

Figure \ref{fig:cases} also plots two trends on these graphs. First, for each posterior draw from the BYM+ model with changepoint effects, marginal snow presence probabilities were propagated recursively from the observed initial state and summed within each WCY to obtain the expected annual number of snow covered weeks. The posterior means of these means and their pointwise 95\% credible intervals are superimposed on the annual counts. The shaded intervals quantify posterior uncertainty (rather than predictive uncertainty). For comparison's sake, a second Poisson regression trend (a log link and a regression response having an intercept and year as its sole predictor) is fitted to $\{ S_k(\boldsymbol{s}) \}_{k=1}^{52}$. The fitted trends summarize long term changes in snow cover, while the observed counts exhibit additional year-to-year variation.

In Dandong, China, the number of snow covered weeks per WCY suggests an overall increase in SCE, whereas the BYM+ fit shows declining trends both before and after the changepoint. In Obihiro, Japan, the Poisson regression trend is approximately flat, while the BYM+ fit shows a decline before the changepoint followed by a slight upward trend afterwards. Despite their shared upward trends, the fitted changepoint model has an upward shift at John Day and a downward shift at Taos. Snow cover seems to be increasing in Quebec City, declining in Novosibirsk, and holding steady in Minneapolis and Winnipeg.

The BYM+ modeled trends seem to track the data well in all cells. The effect of the 1999 changepoint is prominent in the Dandong Cell, shifting observations to a snowier setting. The changepoint shifted the Innsbruck cell to a less snowy state, though the shift is much smaller in magnitude to that of Dandong.

\subsection{The 1999 Changepoint}
\label{Debra2}

Exploring the effects of the 1999 measuring change further, Table \ref{tab:cp_coefficient_summary} summarizes shift magnitude estimates for the change. For the $p_{0,1}$ probabilities, the number of positive/negative shifts is about the same for all three model fits, implying that SCE onset is not overly influenced by the technology change. The $p_{1,0}$ probabilities, however, are estimated to have many more negative shifts (than positive shifts). A smaller $p_{1,0}$ corresponds to greater persistence of recorded snow cover. The sensitivity of annual trend estimates to the inclusion of the shift terms is shown in Tables \ref{tab:model_summary} and \ref{tab:nocp}.

\begin{table}[htbp]
\spacingset{1.12}\small\setlength{\tabcolsep}{5pt}
\centering
\begin{adjustbox}{max width=\linewidth}
\begin{tabular}{cc|cc|cc|cc}
\hline
\multirow{2}{*}{Model} & \multirow{2}{*}{Transition} & \multicolumn{2}{c|}{Positive} & \multicolumn{2}{c|}{Negative} & \multicolumn{2}{c}{Shift magnitude} \\
\cline{3-8}
& & Count ($N_{\mathrm{sig}}$) & 95\% CrI & Count ($N_{\mathrm{sig}}$) & 95\% CrI & Mean & Median \\
\hline
IND & $p_{0,1}$ & 835 (95) & [806, 865] & 783 (147) & [753, 812] & 0.0221 & 0.0660 \\
IND & $p_{1,0}$ & 519 (35) & [489, 546] & 1099 (292) & [1072, 1129] & -0.4545 & -0.4475 \\
\hline
BYM & $p_{0,1}$ & 749 (140) & [711, 821] & 869 (229) & [797, 907] & -0.0663 & -0.0394 \\
BYM & $p_{1,0}$ & 550 (89) & [521, 579] & 1068 (353) & [1039, 1097] & -0.3036 & -0.3120 \\
\hline
BYM+ & $p_{0,1}$ & 802 (163) & [766, 840] & 816 (253) & [778, 852] & -0.0524 & 0.0077 \\
BYM+ & $p_{1,0}$ & 467 (45) & [437, 498] & 1151 (451) & [1120, 1181] & -0.4079 & -0.4043 \\
\hline
\end{tabular}
\end{adjustbox}
\caption{Cell-specific 1999 shifts in the log odds of snow onset ($p_{0,1}$) and ablation ($p_{1,0}$). At each posterior draw, we counted the cells with positive and negative shifts. Each reported count is the posterior median of the corresponding totals, with a central 95\% credible interval in brackets. Parentheses give the numbers of cells whose individual 95\% credible intervals lie entirely above or below zero, respectively. Mean and Median summarize the cell-specific posterior medians of the shift coefficients.}
\label{tab:cp_coefficient_summary}
\end{table}

\subsection{Covariate Effects}

To explore the impact of covariates on the BYM+ model fit, the posterior distributions of $\{ \gamma_k \}$ and $\{ \tilde{\gamma}_k \}$ parameters are now examined. Table \ref{tab:covariates} reports statistics of the BYM+ model fit and shows that all covariates (except longitude in North America) have credible intervals that do not contain zero.

\begin{table}[htbp]
\spacingset{1.12}\small\setlength{\tabcolsep}{5pt}
\centering
\begingroup
\setlength{\tabcolsep}{13pt}
\begin{adjustbox}{max width=\linewidth}
\begin{tabular}{l|c|c|c|c}
\hline
Parameter & Mean & Median & 2.5\% & 97.5\% \\
\hline
$\gamma_{1}$ (lon\_NA) & 0.0159 & 0.0158 & -0.0145 & 0.0466 \\
$\gamma_{2}$ (lon\_EA) & 0.0917 & 0.0919 & 0.0654 & 0.1180 \\
$\gamma_{3}$ (lat) & 0.2411 & 0.2418 & 0.2051 & 0.2754 \\
$\gamma_{4}$ (elev) & 0.2112 & 0.2113 & 0.1898 & 0.2326 \\
$\gamma_{5}$ (temp) & 0.4177 & 0.4182 & 0.3875 & 0.4476 \\
$\tilde{\gamma}_{1}$ (lon\_NA) & -0.0104 & -0.0104 & -0.0564 & 0.0347 \\
$\tilde{\gamma}_{2}$ (lon\_EA) & -0.2741 & -0.2736 & -0.3121 & -0.2373 \\
$\tilde{\gamma}_{3}$ (lat) & -0.3433 & -0.3432 & -0.3880 & -0.2997 \\
$\tilde{\gamma}_{4}$ (elev) & -0.1347 & -0.1345 & -0.1581 & -0.1112 \\
$\tilde{\gamma}_{5}$ (temp) & 0.2309 & 0.2308 & 0.2012 & 0.2609 \\
\hline
\end{tabular}
\end{adjustbox}
\caption{Posterior summaries of the covariate regression coefficients in the BYM+ model containing covariates. The last two columns list endpoints of the equal-tailed 95\% credible intervals. }
\label{tab:covariates}
\endgroup
\end{table}

\begin{figure}[htbp]
\centering
\begin{subfigure}{0.48\linewidth}
\centering
\includegraphics[width=\linewidth]{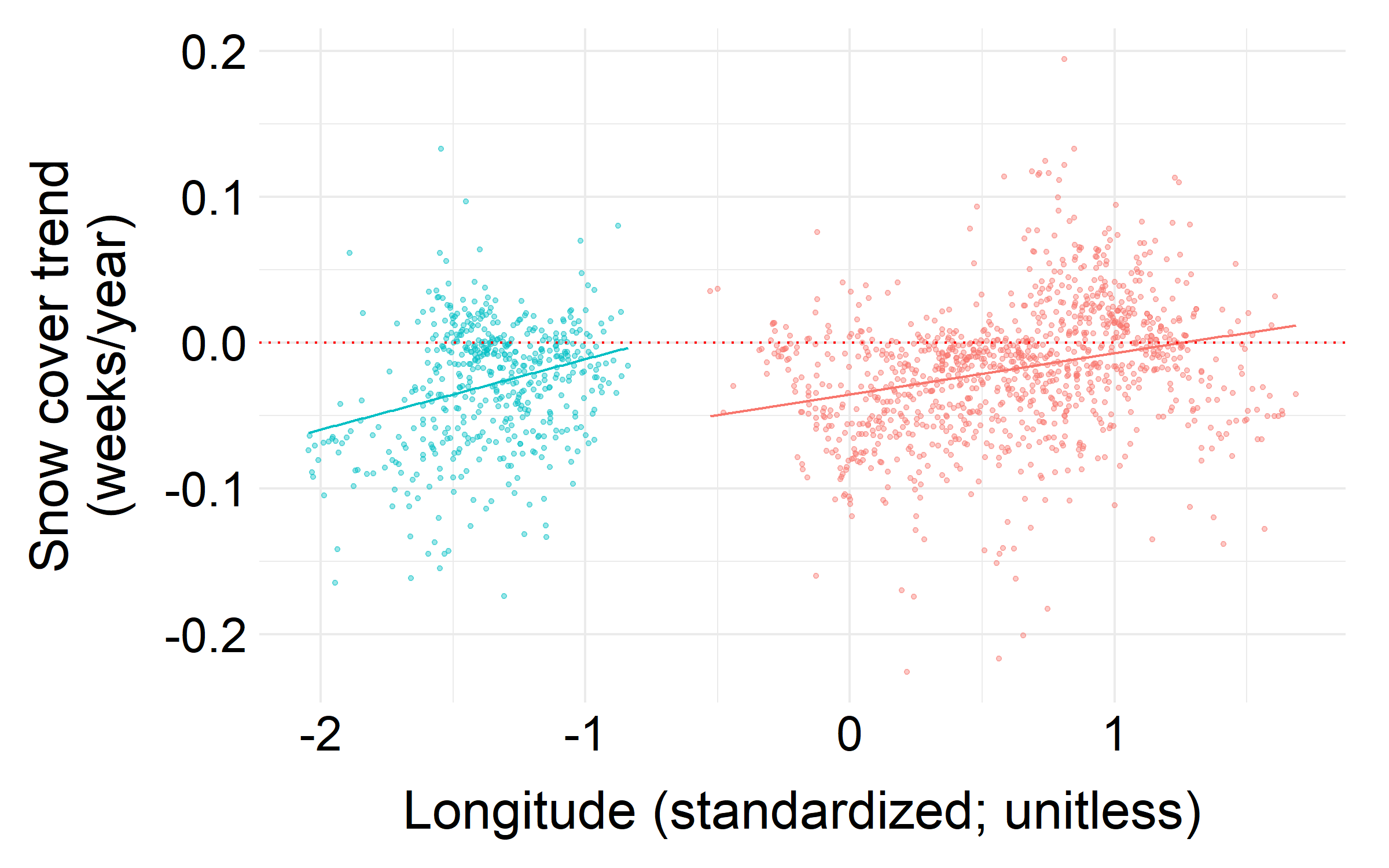}
\caption{Trend vs Longitude}
\end{subfigure}
\hfill
\begin{subfigure}{0.48\linewidth}
\centering        \includegraphics[width=\linewidth]{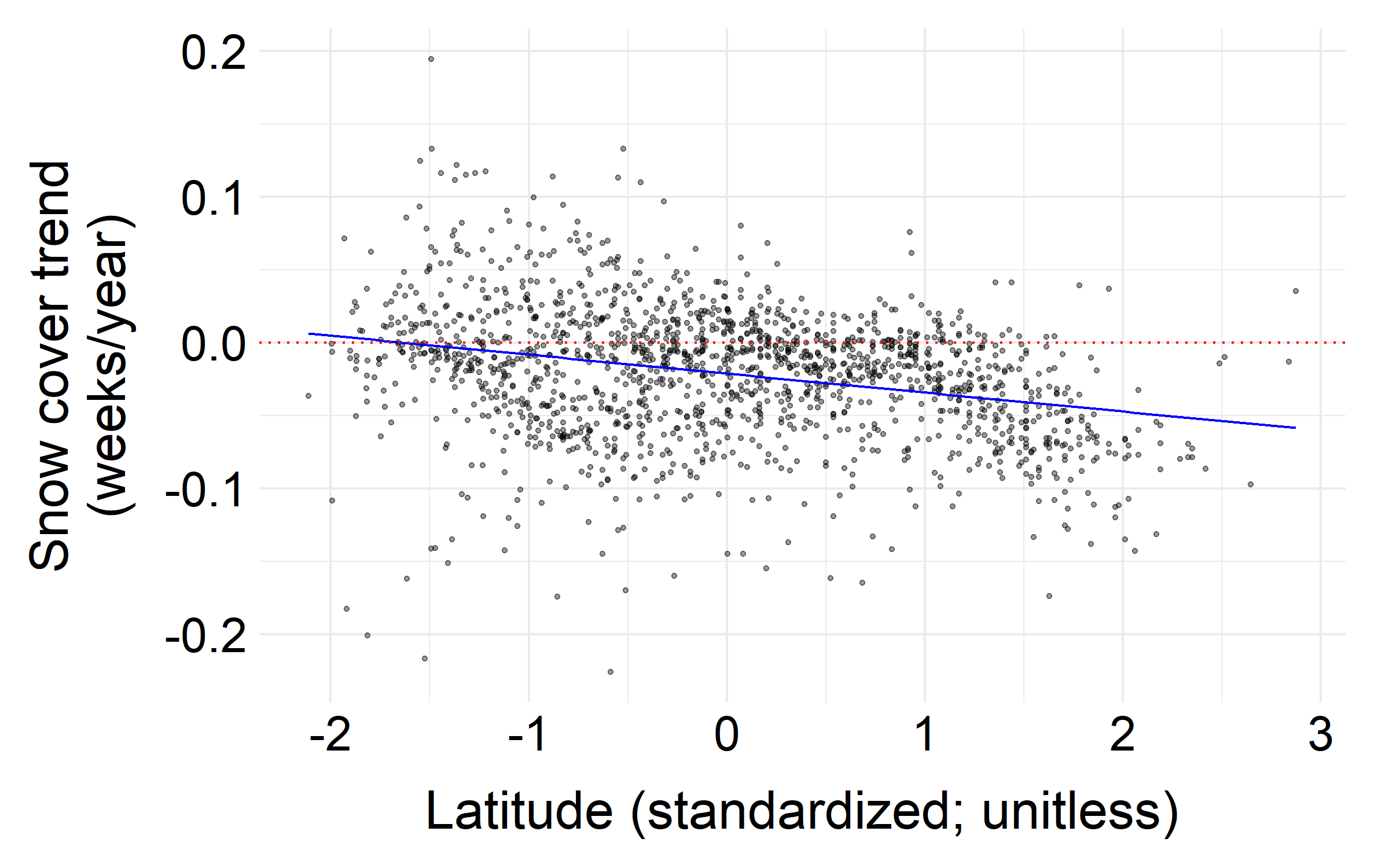}
\caption{Trend vs Latitude}
\end{subfigure}
\vspace{0.5em}
\begin{subfigure}{0.48\linewidth}
\centering
\includegraphics[width=\linewidth]{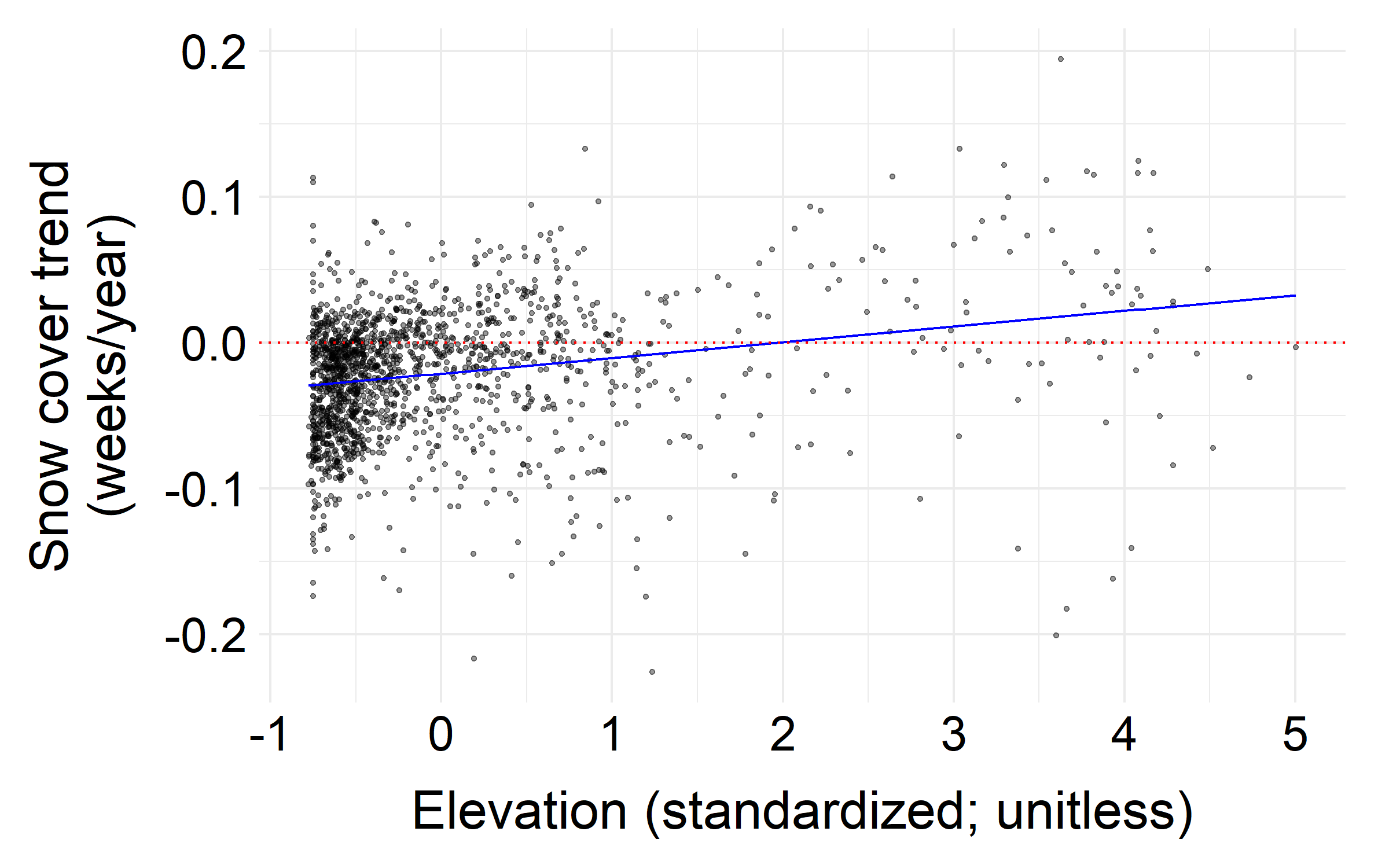}
\caption{Trend vs Elevation}
\label{fig:trendvselev}
\end{subfigure}
\hfill
\begin{subfigure}{0.48\linewidth}
\centering \includegraphics[width=\linewidth]{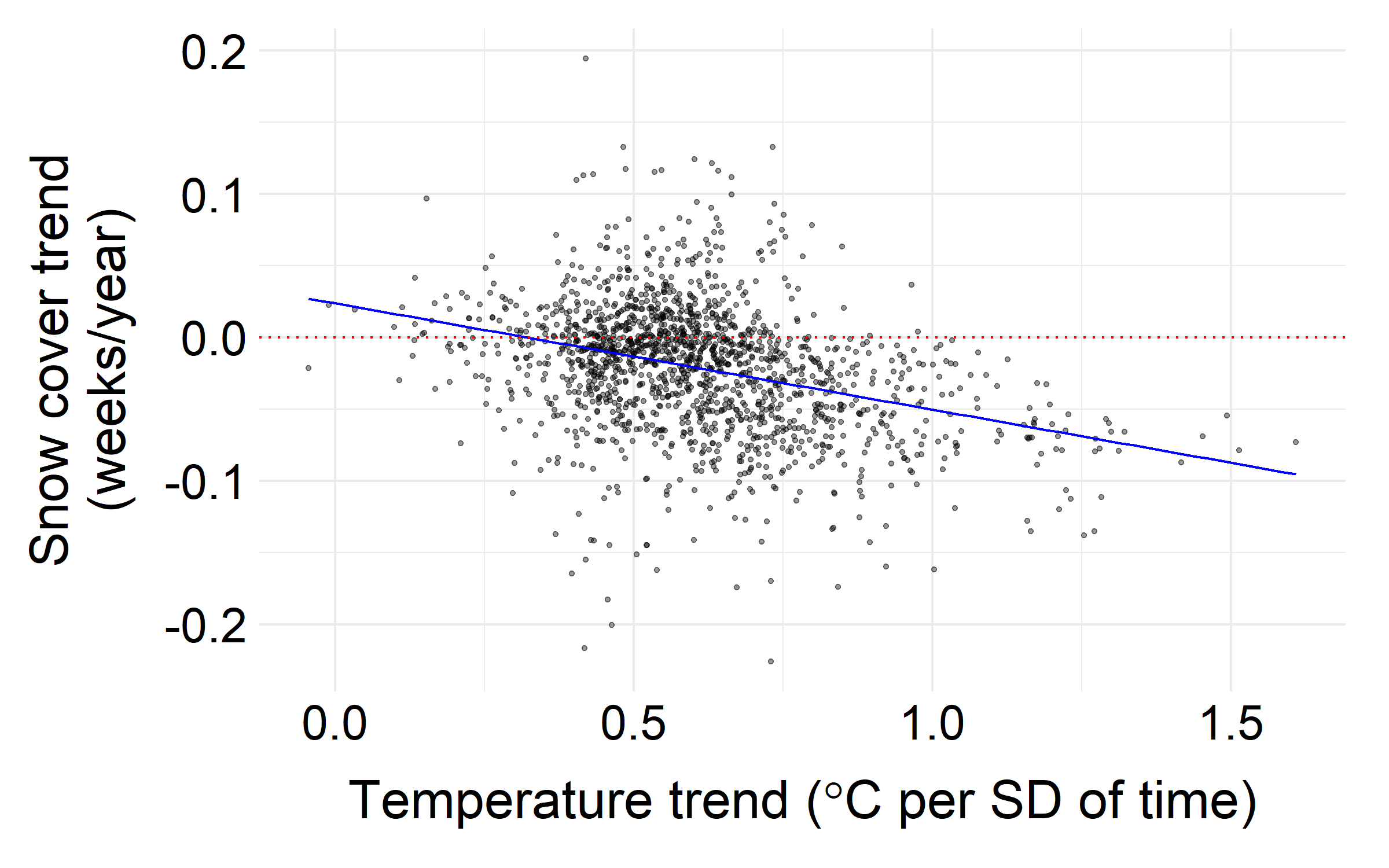}
\caption{Trend vs Temperature Trend}
\end{subfigure}
\caption{Scatterplots of estimated trends against our covariates (longitude, latitude, elevation, and temperature trend) under the BYM+ model. Least squares fitted lines are shown for the plots. The covariates were standardized in the longitude, latitude, and elevation plots. The least squares lines in the longitude plot were fitted separately for the two NH land masses (North America, left; Europe and Asia, right).}
\label{fig:trend_covariates}
\end{figure}

The annual SCE trend depends on both transition probabilities throughout the record. To help interpret the covariate effects, Figure~\ref{fig:trend_covariates} plots the estimated annual trends against three standardized covariates (longitude, latitude, and elevation) and the local temperature trend. To estimate the temperature trend in each cell, we regress temperature in degrees Celsius on week-of-year indicators and standardized time $u_t$, obtained by centering $t$ and dividing by its sample standard deviation over the full record.
\[
{\mathcal T}(\boldsymbol{s}, t) = \mu_{w_t}(\boldsymbol{s}) + \alpha(\boldsymbol{s}) u_t + \epsilon_t(\boldsymbol{s}).
\]
The horizontal axis shows $\hat{\alpha}(\boldsymbol{s})$ in degrees Celsius per standard deviation of time.

The results show that increasing latitude tends to reduce SCE trends, supporting our previous finding that snow cover in the Arctic is rapidly receding. A rapidly changing Arctic is a common theme in the climate sciences \citep{bormann2018estimating}. Increasing elevations tend to increase SCE trends. Longitudes in North America do not appear to influence the SCE trends, while European/Asian longitudes influence trends, with the eastern part of the region seeing SCE advances. The lowest scatterplot shows that increasing temperature trends are associated with SCE losses, almost uniformly so in cells with the largest temperature trends. This is expected as snow melts when the temperature warms above freezing. Other summaries of the temperatures (beyond linear trends) may be worth considering, but we do not do so here.

\subsection{Seasonal Trend Structures}

\begin{figure}[htbp]
\centering
\begin{subfigure}[b]{1\textwidth}
\includegraphics[width=\textwidth]{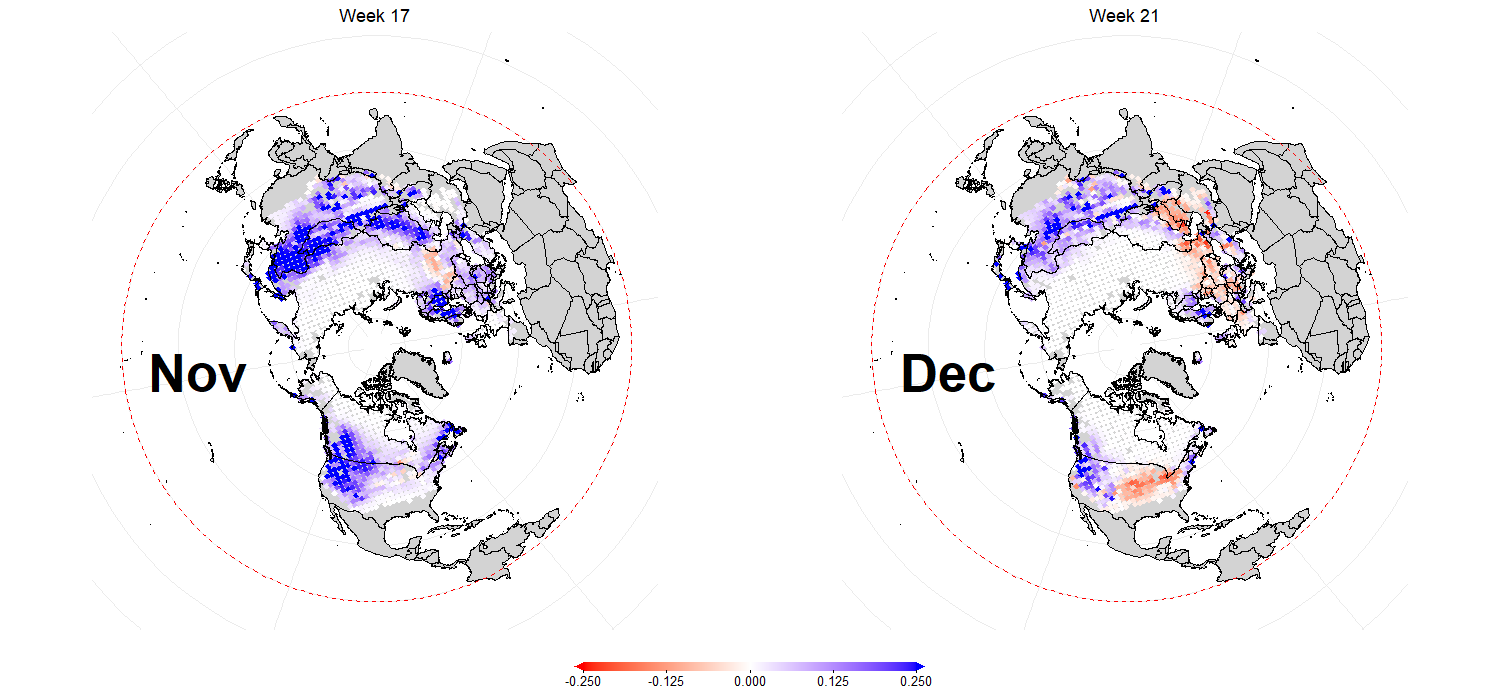}
\caption{Weeks 17 and 21 (late November and late December).}
\label{fig:fall_winter}
\end{subfigure}
\vfill
\begin{subfigure}[b]{1\textwidth}
\includegraphics[width=\textwidth]{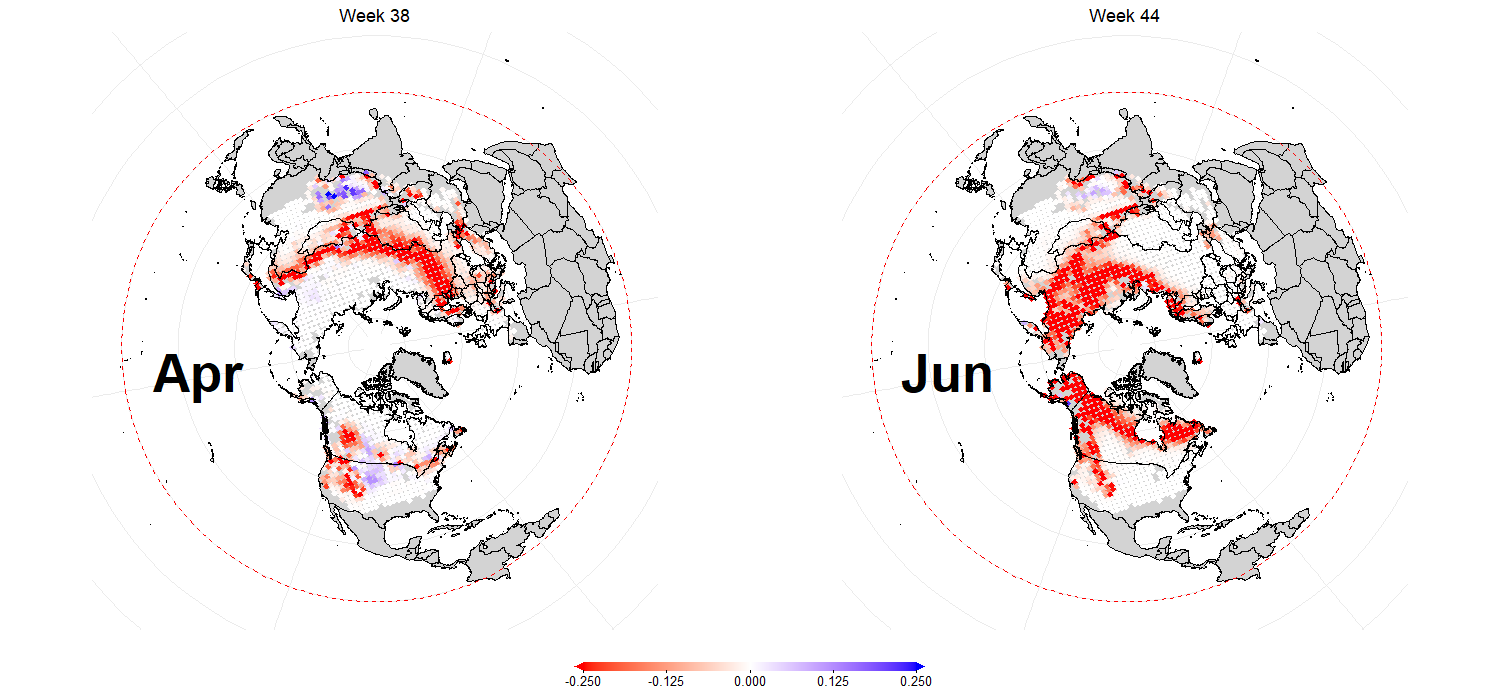}
\caption{Weeks 38 and 44 (late April and early June).}
\label{fig:springs}
\end{subfigure}
\caption{Posterior mean changes in snow cover probability, $51R_w(\boldsymbol{s})$, for four selected weeks under BYM+. For each week, we subtract the probability in the first year from that in the last year. The color scale saturates at $-0.25$ and $0.25$.}
\label{fig:examples}
\end{figure}

Figure~\ref{fig:examples} shows how the probability of snow cover changed from the first to the last winter-centered year under BYM+. For each cell we report the posterior mean of $51R_w(\boldsymbol{s})$ for weeks 17 and 21 (around Thanksgiving and Christmas) and weeks 38 and 44 (late April and early June, respectively).

The \hyperref[app:film]{supplementary animation} shows changes in snow cover probability for all 52 weeks under the BYM+ model. Figure \ref{fig:examples} and this movie reveal some very interesting structures.  First, trends are very seasonal, with many cells experiencing increasing trends at the start of the NH snow season and decreasing trends at the end of it. In fact, the movie shows a ``wave" of increasing SCE trends migrating southward over the continents shortly after the snow season commences. As most of these high-latitude cells remain snow covered thereafter, there is little trend to flag during the next few months. However, SCE losses begin to mount in the mid-latitudes during their Spring weeks. SCE losses then move northward, becoming highly prominent during the Arctic's Spring. Overall, the snow season seems to be shifting to an earlier occurrence.

\section{Discussion}
\label{sec:discussion}

This paper developed a model and estimation methods for a spatial-temporal zero-one data set and used it to estimate snow cover trends in weekly data for the last 52 years in the NH. Snow was gauged to be declining in more cells than advancing, with Arctic and European losses being the most prominent. While one might expect SCE to exhibit widespread decreases due to recent widespread anthropogenic warming, a complex pattern of increases and decreases was found in annual SCE trends globally (Figure \ref{fig:Debra}). Despite general SCE losses, cells with increasing SCEs were encountered, especially in Eastern Asia.

Seasonal patterns in the SCE trends were also evident, with the snow season shifting to earlier in the WCY. Spring ablation occurs earlier in the calendar year (Figure \ref{fig:springs}), which has implications for regions relying on snowpack as a water source in a warming climate \citep{CA5}. Our results also suggest an earlier onset of the snow cover season in the mid-latitudes (see the November plot in Figure \ref{fig:examples}), despite warming temperatures during this time. This is consistent with the IPCC's special report on the cryosphere \citep{vaughan2013observations} and must be the result of an increase in precipitation on sub-freezing days. Indeed, climate models project robust wintertime precipitation increases from the mid to high latitudes.
This may also explain our discovered SCE increases with altitude (see Figure \ref{fig:trendvselev}); however, at lower elevations, changes in early winter storm frequencies and/or magnitudes cannot be ruled out as responsible \citep{kunkel2016trends}. In the Western United States, where a profound November SCE increase was seen, Autumn mean precipitation has actually declined (Figure 7.1 in \cite{easterling2017precipitation}), even though the number of extreme snowfall days has increased \citep{kluver2015regionalization} along with autumn extreme precipitation \citep{risser2019detected, risser2024anthropogenic}. The interplay between an earlier Spring ablation and increased early season snowfall induces a complicated annual SCE trend pattern (Figure \ref{fig:Debra}). However, as the climate continues to warm, ablation will occur even earlier.  Early season SCE increases will also likely change, perhaps moving to higher latitudes, and further changing annual SCE trends.

Some additional statistical issues also merit discussion. First, memory properties in the model's temporal autocovariances at a fixed cell may be worth further scrutinizing. Specifically, a periodic two-state Markov chain model for a fixed cell (sans trends) generally converges quickly to a periodically stationary limit distribution. An implication of this is that the autocovariance function of $\{ X_t(\boldsymbol{s}) \}$ decays quickly to zero (in lag). In fact, $X_t(\boldsymbol{s})$ and $X_{t+52}(\boldsymbol{s})$ --- observations during the same week of two adjacent years --- are virtually uncorrelated in our model fits. While empirical investigations confirm rapidly decaying temporal autocovariances in our SCE data, longer memory autocovariances could widen credible intervals of our trends. It would be a significant endeavor to develop a seasonal temporal model with large intra-year autocovariances; see \citep{kong2023seasonal} for general seasonal count time series modeling.

Second, our seasonality and trend parametrizations were rudimentary; other forms can be investigated. Indeed, if a linear trend (on the logit scale) were physical truth, cells would become perpetually snow covered or snow free in the future. This said, linear trends quantify average change rates within the range of the data and are easily interpretable. Extrapolations outside the data range should be done with care. A quadratic time trend component was explored in the BYM+ model fit, but produced inferior WAIC scores. The simple single sine wave parameterizations used are symmetric in season.  In many mid latitude cells, the climatological ascent from winter to summer takes place more slowly than the descent from summer to winter. We experimented with adding higher order Fourier harmonics in our parametrizations to account for such aspects, but did not find a consistent frequency that was significant across a majority of cells. Wavelet expansions were not considered.

Third, our computational techniques do not scale particularly well to massive data sets; here, variational Bayes or neural network inference techniques may prove useful. For example, one could extend the spatial deep convolutional neural networks of \citep{wang2025spatial} to the spatial-temporal case for binary data.

Finally, modification of our methods will be needed should the data begin reporting the percentage (or fractional amount) of snow coverage in the cells. Two modeling routes are apparent here. In one, our Markov chain techniques could allow for three states, two of which encompass a completely snow free cell and a completely snow covered cell. Conditional on the intermediate state of a partially snow covered cell, another hierarchical model layer (say with beta distributions) could govern snow proportions within the cell. A second modeling route takes a latent Gaussian spatial-temporal process and transforms (clips) it into a spatial-temporal process whose marginal distribution at each time and cell has point masses at zero and unity and an absolutely continuous component supported over $(0,1)$. These Gaussian transformation tactics were explored in \cite{lund2026multiple} for changepoint problems. In both routes, obtaining likelihood expressions is key. Modeling snow depths will also take different methods. However, the storage equation models of \cite{Woody_etal_2009} and \cite{lee2020trend} could be extended to spatial domains via similar modeling tactics to those conducted here.

\spacingset{1.10}\small
\section*{Acknowledgements}
The authors thank two referees and the Editor for comments that substantially improved this paper. The authors acknowledge NSF support from awards DMS-2113592 and NCSE-2215169.

\section*{Supplementary material}
Appendices~\ref{app:derivation}--\ref{app:computation} give the MCMC algorithms, diagnostics, and computational details. The accompanying animation, \texttt{animation\_bym\_plus\_cp.gif}, is available from the ancillary files on arXiv.

\section*{Data availability}
The NOAA Northern Hemisphere Snow Cover Extent Climate Data Record (Version~1) is available from the Rutgers Global Snow Lab (\url{https://climate.rutgers.edu/snowcover/}). The ERA5 temperature data are available from the Copernicus Climate Data Store (\url{https://cds.climate.copernicus.eu/}).

\section*{Declaration of Generative AI Use}
The authors used OpenAI Codex to assist with computer programming and English language editing. The authors reviewed and verified the AI-assisted content and take full responsibility for the accuracy and integrity of the manuscript.

\clearpage
\appendix\normalsize
\setcounter{figure}{0}
\setcounter{table}{0}
\setcounter{equation}{0}
\renewcommand{\thefigure}{S\arabic{figure}}
\renewcommand{\thetable}{S\arabic{table}}
\renewcommand{\theequation}{S\arabic{equation}}
\renewcommand{\theHfigure}{sup.\arabic{figure}}
\renewcommand{\theHtable}{sup.\arabic{table}}
\renewcommand{\theHequation}{sup.\arabic{equation}}
\spacingset{1.16}\small
\section{MCMC Sampling Details for the BYM Models}
\label{app:derivation}

Our P\'olya-Gamma augmentation introduces a latent variable $\omega_t(\boldsymbol{s})$ for each $X_t(\boldsymbol{s})$ that aids posterior sampling.  For the product $L_{0,0}L_{0,1}$ in Section~\ref{sec:inference}, we use the following P\'olya-Gamma representation.
\begin{align}
\label{eq:pg}
L_{0,0}(\{ X_t(\boldsymbol{s}) \}_{\boldsymbol{s} \in {\cal S},~t>1}&|
\boldsymbol{\Theta}, \{ X_t(\boldsymbol{s}) \}_{\boldsymbol{s} \in {\cal S},t=1})\times
L_{0,1}(\{ X_t(\boldsymbol{s}) \}_{\boldsymbol{s} \in {\cal S},~t>1}|
\boldsymbol{\Theta}, \{ X_t(\boldsymbol{s}) \}_{\boldsymbol{s} \in {\cal S},t=1}) \nonumber \\
&= \prod_{\boldsymbol{s} \in\mathcal{S}}\prod_{t=1}^{n-1}
\left\{\frac{[e^{\phi(\boldsymbol{s}, \boldsymbol{\Theta}(\boldsymbol{s},t))}]^{X_{t+1}(\boldsymbol{s})}}%
{1+e^{\phi(\boldsymbol{s},\boldsymbol{\Theta}(\boldsymbol{s},t))}}\right\}^{\mathcal{I}_{[X_t(\boldsymbol{s})=0]}} \nonumber \\
&= \prod_{\boldsymbol{s}\in \mathcal{S}}\prod_{t=1}^{n-1}
\left(\frac{1}{2} e^{ \varkappa_{t}(\boldsymbol{s}) \phi(\boldsymbol{s},\boldsymbol{\Theta}(\boldsymbol{s},t))}
\int_0^\infty e^{-y \phi(\boldsymbol{s},\boldsymbol{\Theta}(\boldsymbol{s},t))^2/2}\,
\mbox{PG}(y|1,0)\,dy \right)^{\mathcal{I}_{[X_t(\boldsymbol{s})=0]}} \nonumber \\
&= \prod_{\boldsymbol{s}\in \mathcal{S}}\prod_{t \in {\cal N}_0(\boldsymbol{s})}
\left(\frac{1}{2} e^{ \varkappa_{t}(\boldsymbol{s}) \phi(\boldsymbol{s},\boldsymbol{\Theta}(\boldsymbol{s},t))}
\int_0^\infty e^{-y \phi(\boldsymbol{s},\boldsymbol{\Theta}(\boldsymbol{s},t))^2/2}\,
\mbox{PG}(y|1,0)\, d y \right),
\end{align}
where PG$(y|b,c)$ denotes a P\'olya-Gamma probability density function with parameters $b$ and $c$, $\varkappa_{t}(\boldsymbol{s}) = X_{t+1}(\boldsymbol{s}) - 1/2$, $\phi(\boldsymbol{s},\boldsymbol{\Theta}(\boldsymbol{s},t)) = \mbox{logit}(p_{0,1}(\boldsymbol{s}, t | \boldsymbol{\Theta}(\boldsymbol{s},t)))$, and ${\cal N}_0(\boldsymbol{s})= \{ t \in \{ 1, \ldots, n-1 \}: X_t(\boldsymbol{s}) =0 \}$. The second equality in (\ref{eq:pg}) is discussed in \cite{polson2013bayesian}.  Likewise, $L_{1,0}L_{1,1}$ only depends on the tilded parameters and can be dealt with free of the non-tilded parameters. Here, $\varkappa_t(\boldsymbol{s})$ changes to $\tilde{\varkappa}_t(\boldsymbol{s})=|X_{t+1}(\boldsymbol{s})-1|-1/2$, $\phi(\boldsymbol{s},\boldsymbol{\Theta}(\boldsymbol{s},t))$ changes to $\tilde{\phi}(\boldsymbol{s},\boldsymbol{\Theta}(\boldsymbol{s},t))=\mbox{logit}(p_{1,0}(\boldsymbol{s}, t | \boldsymbol{\Theta}(\boldsymbol{s},t)))$, and $\mathcal{N}_0(\boldsymbol{s})$ changes to $\mathcal{N}_1(\boldsymbol{s})=\{ t \in \{ 1, \ldots, n-1 \}: X_t(\boldsymbol{s}) = 1\}$.

The rest of this section discusses sampling of the other parameters.

\subsection{Augmented Variables}

As shown by \cite{polson2013bayesian}, the full conditional distribution of $\omega_t(\boldsymbol{s})$ is P\'olya-Gamma with parameters $b=1$ and
\[
c = \sum_{i=1}^4\sum_{j=1}^2\eta_{i,j}(\boldsymbol{s})\tau_{i,j}(w_t)d_{i,j}(t)+ z_t \psi_t(\boldsymbol{s})+\beta_{\mathrm{cp}}(\boldsymbol{s})\mathcal{I}_{[t>52(1999-1972)]},
\]
where
\[
\psi_t(\boldsymbol{s})=
\gamma_1\lambda_1(\boldsymbol{s}) +
\gamma_2\lambda_2(\boldsymbol{s}) +
\gamma_3\mathscr{L}(\bm{s})+\gamma_4\mathscr{E}(\bm{s}) + \gamma_5\mathscr{T}(\bm{s},t),
\]
and $z_t$ is standardized time as defined in Section~\ref{sec:temporal}. With $\theta(t)=2\pi t/W$, the seasonal and trend terms are
\begin{eqnarray*}
\boldsymbol{d}(t) =
\begin{bmatrix}
1 & \cos\theta(t) & \sin\theta(t) & z_t \\
1 & \cos\theta(t) & \sin\theta(t) & z_t \\
\end{bmatrix}^\prime.
\end{eqnarray*}
Here, $d_{i,j}(t)$ denotes the entry in the $i$th row and $j$th column of $\boldsymbol{d}(t)$. The tilded case is handled analogously.

\subsection{Spatial Parameters and Covariate Effects}

The spatial parameters, covariate effects, and cell-specific changepoint effects are sampled jointly. Their corresponding design matrices are constructed separately and then combined column-wise.

To sample from the posterior of the non-tilded parameters $\{ \eta_{i,j}(\boldsymbol{s}) \}$, we need to construct our logistic regression design matrix and merge these with a regression coefficient vector. To do this, stack the components of $\boldsymbol{\eta}(\boldsymbol{s})$ (over all spatial cells) into an $8S$-dimensional vector $\boldsymbol{\vartheta}_\eta$. The cell order used in stacking is not particularly relevant as long as it is done consistently. The same stacking is done for the tilded parameters and yields $\tilde{\boldsymbol{\vartheta}}_\eta$.

We now construct our design matrix for the parameters in $\boldsymbol{\vartheta}_\eta$; arguments for the parameters in $\tilde{\boldsymbol{\vartheta}}_\eta$ are similar. The design matrix for $\boldsymbol{\vartheta}_\eta$ is an $n_0 \times 8 S$ dimensional sparse matrix $\boldsymbol{H}_\eta$, where $n_0$ is the number of elements in the set $\{ X_t(\boldsymbol{s}) = 0 : t \in \{ 1, 2, \ldots, n-1 \}, \boldsymbol{s} \in \boldsymbol{\mathcal{S}}\}$.  To construct this matrix, the vectorized outer product (flattened row-wise) of vectors $\mathbf{a}$ and $\mathbf{b}$ of lengths $m$ and $n$, respectively, is defined as
\[
\mathbf{a} \star \mathbf{b} = (a_1 b_1, a_1 b_2, \ldots, a_1 b_n,\
a_2 b_1, a_2 b_2, \ldots, a_2 b_n,\
                               \ldots,
                               \
                               a_m b_1, \ldots, a_m b_n).
\]
Let $\boldsymbol{\xi}_{i}$ be a length-$S$ vector with all zero entries except unity in the $i$th position.

The design matrix $\boldsymbol{H}_\eta$ is constructed blockwise:
\[
\boldsymbol{H}_\eta =
\begin{bmatrix}
\boldsymbol{H}_{\eta,1}^\prime & \boldsymbol{H}_{\eta,2}^\prime & \ldots & \boldsymbol{H}_{\eta,S}^\prime
\end{bmatrix}^\prime.
\]
With the $\ell$th spatial cell denoted by $\boldsymbol{s}_\ell$, $n_0(\boldsymbol{s}_\ell)$ the number of zero observations at cell $\boldsymbol{s}_\ell$, and the $k$th ordered time $t$ where $X_{t}(\boldsymbol{s}_\ell)=0$ by $t_k(\boldsymbol{s}_\ell)$, $k \in \{ 1, 2, \ldots, n_0(\boldsymbol{s}_\ell) \}$, the $k$th row of the $n_0(\boldsymbol{s}_\ell) \times 8S$ matrix ${\bf H}_{\eta,\ell}$ is $\boldsymbol{d}^\eta(t_k(\boldsymbol{s}_\ell)) \star \boldsymbol{\xi}_\ell$, where $\boldsymbol{d}^\eta(t)$ is the vectorized $\boldsymbol{d}(t)$ scaled by weekly parameters at the current MCMC iteration:
\[\begin{aligned}&
\big(
\tau_{1,1}(w_t),\,
\tau_{1,2}(w_t),\,
\cos\theta(t)\tau_{2,1}(w_t),\,
\cos\theta(t)\tau_{2,2}(w_t),\,\\&\qquad
\sin\theta(t)\tau_{3,1}(w_t),\,
\sin\theta(t)\tau_{3,2}(w_t),\,
z_t\,\tau_{4,1}(w_t),\,
z_t\,\tau_{4,2}(w_t)
\big)^\prime.
\end{aligned}\]
For the covariate and changepoint effects, the $n_0 \times (5+S)$ design matrix $\bm{H}_{\text{cov}}$ is constructed for the parameters in $\bm{\beta}_{\mbox{cov}}:=(\gamma_1,\gamma_2,\gamma_3,\gamma_4,\gamma_5,\beta_{\mathrm{cp}}(\boldsymbol{s}_1),\ldots,\beta_{\mathrm{cp}}(\boldsymbol{s}_S))^\top$. Its first five columns contain the standardized covariates multiplied by $z_t$. The remaining $S$ columns contain the cell indicators multiplied by the 1999 shift indicator alone.

Denote the length-$(9S+5)$ vector $(\bm{\vartheta}_\eta, \bm{\beta}_{\mbox{cov}})$ as $\bm{\vartheta}_{\eta:\mbox{cov}}$ and the column-wise combined $n_0 \times (9S+5)$ design matrix as $\bm{H}_{\eta:\mbox{cov}}$. The conditional distribution of $\bm{\vartheta}_{\eta:\mbox{cov}}$ given all else can be shown to have the multivariate Gaussian form
\[
\boldsymbol{\vartheta}_{\eta:\mbox{cov}} \,\big|\, \{X_t(\boldsymbol{s})\}, \{\omega_t(\boldsymbol{s})\}, \boldsymbol{\Theta}_{-\boldsymbol{\vartheta}_{\eta:\mbox{cov}}}
\sim \mbox{MVN}_{9S+5} \big(\boldsymbol{m}_{\eta:\mbox{cov}}, \boldsymbol{V}_{\eta:\mbox{cov}}\big),
\]
where $\boldsymbol{\Theta}_{-\boldsymbol{\vartheta}_{\eta:\mbox{cov}}}$ denotes all elements of $\boldsymbol{\Theta}$ except those in $\boldsymbol{\vartheta}_{\eta:\mbox{cov}}$, and
\[
\boldsymbol{V}_{\eta:\mbox{cov}}^{-1} = \boldsymbol{H}_{\eta:\mbox{cov}}^\prime\boldsymbol{O}\boldsymbol{H}_{\eta:\mbox{cov}}+\boldsymbol{B}_{\eta:\mbox{cov}}^{-1}, \quad
\boldsymbol{m}_{\eta:\mbox{cov}} = \boldsymbol{V}_{\eta:\mbox{cov}}(\boldsymbol{H}_{\eta:\mbox{cov}}^\prime\boldsymbol{\varkappa}+
\boldsymbol{B}_{\eta:\mbox{cov}}^{-1}\boldsymbol{\zeta}_{\eta:\mbox{cov}}).
\]
Here, $\boldsymbol{\zeta}_{\eta:\mbox{cov}}$ is the prior mean for $\boldsymbol{\vartheta}_{\eta:\mbox{cov}}$ (usually set to zero), and $\boldsymbol{B}_{\eta:\mbox{cov}}^{-1}$ is the corresponding $(9S+5) \times (9S+5)$ block diagonal prior precision matrix of $\boldsymbol{\vartheta}_{\eta:\mbox{cov}}$, constructed via the BYM structure:
\[
\renewcommand{\arraystretch}{0.7}
\boldsymbol{B}^{-1} =
\begin{bmatrix}
\bm{D}-\bm{A} & \mathbf{0}_{S\times S} & \mathbf{0}_{S\times S} & \mathbf{0}_{S\times S} & \cdots & \mathbf{0}_{S\times S} & \mathbf{0}_{S\times S} & \mathbf{0}_{S\times 5} & \mathbf{0}_{S\times S}\\
\mathbf{0}_{S\times S} & \boldsymbol{I}_S & \mathbf{0}_{S\times S} & \mathbf{0}_{S\times S} & \cdots & \mathbf{0}_{S\times S} & \mathbf{0}_{S\times S}  & \mathbf{0}_{S\times 5} & \mathbf{0}_{S\times S}\\
\mathbf{0}_{S\times S} & \mathbf{0}_{S\times S} & \bm{D}-\bm{A} & \mathbf{0}_{S\times S} & \cdots & \mathbf{0}_{S\times S} & \mathbf{0}_{S\times S} & \mathbf{0}_{S\times 5} & \mathbf{0}_{S\times S}\\
\mathbf{0}_{S\times S} & \mathbf{0}_{S\times S} & \mathbf{0}_{S\times S} & \boldsymbol{I}_S & \cdots & \mathbf{0}_{S\times S} & \mathbf{0}_{S\times S} & \mathbf{0}_{S\times 5} & \mathbf{0}_{S\times S}\\
\vdots & \vdots & \vdots & \vdots & \ddots & \vdots & \vdots & \vdots & \vdots\\
\mathbf{0}_{S\times S} & \mathbf{0}_{S\times S} & \mathbf{0}_{S\times S} & \mathbf{0}_{S\times S} & \cdots & \bm{D}-\bm{A} & \mathbf{0}_{S\times S}  & \mathbf{0}_{S\times 5} & \mathbf{0}_{S\times S} \\
\mathbf{0}_{S\times S} & \mathbf{0}_{S\times S} & \mathbf{0}_{S\times S} & \mathbf{0}_{S\times S} & \cdots & \mathbf{0}_{S\times S} & \boldsymbol{I}_S  & \mathbf{0}_{S\times 5} & \mathbf{0}_{S\times S}\\
\mathbf{0}_{5\times S} & \mathbf{0}_{5\times S} & \mathbf{0}_{5\times S} & \mathbf{0}_{5\times S} & \cdots & \mathbf{0}_{5\times S} & \mathbf{0}_{5\times S}  & \boldsymbol{I}_5/9 & \mathbf{0}_{5\times S} \\
\mathbf{0}_{S\times S}& \mathbf{0}_{S\times S}& \mathbf{0}_{S\times S}& \mathbf{0}_{S\times S} & \cdots & \mathbf{0}_{S\times S}& \mathbf{0}_{S\times S}& \mathbf{0}_{S\times 5} & \boldsymbol{I}_S/9
\end{bmatrix}.
\]
Here, $\boldsymbol{0}_{k_1 \times k_2}$ denotes a $k_1 \times k_2$ zero matrix and the $n_0 \times n_0$ matrix $\boldsymbol{O}$ is diagonal with non-zero elements stacked as $\omega_t(\boldsymbol{s})$. Similarly, the length $n_0$ vector $\boldsymbol{\varkappa}$ contains the stacked $\varkappa_t(\boldsymbol{s})$ values. Inference for the tilded parameters follows a similar scheme. In this case, the design matrix $\tilde{\boldsymbol{H}}_{\eta:\mbox{cov}}$, augmented variable $\tilde{\omega}_t(\boldsymbol{s})$, diagonal matrix $\tilde{\boldsymbol{O}}$, and $\tilde{\boldsymbol{\varkappa}}$ need to be calculated.

\subsection{Weekly Features}

We first consider the parameters governing the zero-one SCE transitions, denoted by $\{ \tau_{i,j}(w) \}$.  Let $\boldsymbol{\vartheta}_\tau$ denote the stacked $8W$-dimensional parameter vector of these parameters.  We now turn to constructing a design matrix for $\boldsymbol{\vartheta}_\tau$. For one-zero transitions, the parameters are stacked into $\tilde{\boldsymbol{\vartheta}}_\tau$, and the arguments are analogous.

Similar to $\boldsymbol{\xi}_i$, let $\boldsymbol{\iota}_i$ be a length-$W$ vector containing all zero entries except unity in the $i$th week. The design matrix $\boldsymbol{H}_\tau$ is constructed in blocks:
\[
\boldsymbol{H}_\tau =
\begin{bmatrix}
\boldsymbol{H}_{\tau,1}^\prime & \boldsymbol{H}_{\tau,2}^\prime & \ldots & \boldsymbol{H}_{\tau,W}^\prime
\end{bmatrix}^\prime,
\]
where the block $\boldsymbol{H}_{\tau,w}$ has $8W$ columns and one row for each snow-free source observation in week $w$. We construct this block by stacking the cell-specific matrices
\[
\boldsymbol{H}_{\tau,w} =
\begin{bmatrix}
\boldsymbol{H}_{\tau,w,1}^\prime & \boldsymbol{H}_{\tau,w,2}^\prime & \ldots & \boldsymbol{H}_{\tau,w,S}^\prime
\end{bmatrix}^\prime.
\]
Each $\boldsymbol{H}_{\tau, w,\ell}$ is an $n_0(w,\boldsymbol{s}_\ell) \times 8W$-dimensional matrix, with $n_0(w,\boldsymbol{s}_\ell)$ denoting the number of snow free observations in week $w$ at cell $\boldsymbol{s}_\ell$.

Let $t_k(w,\boldsymbol{s}_\ell)$ be the $k$th time during week $w$ where $X_{t_k}(\boldsymbol{s}_\ell)=0$. The $k$th row of $\boldsymbol{H}_{\tau,w,\ell}$ is $\boldsymbol{d}^\tau(t_k(w,\boldsymbol{s}_\ell)) \star \iota_w$, where $\boldsymbol{d}^\tau(t_k(w,\boldsymbol{s}_\ell))$ is the vectorized $\boldsymbol{d}(t)$ multiplied by $\{\eta_{i,j}(\boldsymbol{s}_\ell)\}$ at cell $\boldsymbol{s}_\ell$:
\begin{align}
\big(
\eta_{1,1}(\boldsymbol{s}_\ell),\,
\eta_{1,2}(\boldsymbol{s}_\ell),\,
&\cos\theta(t_k(w,\boldsymbol{s}_\ell))\eta_{2,1}(\boldsymbol{s}_\ell),\,
\cos\theta(t_k(w,\boldsymbol{s}_\ell))\eta_{2,2}(\boldsymbol{s}_\ell),\,  \nonumber \\
&\sin\theta(t_k(w,\boldsymbol{s}_\ell))\eta_{3,1}(\boldsymbol{s}_\ell),\,
\sin\theta(t_k(w,\boldsymbol{s}_\ell))\eta_{3,2}(\boldsymbol{s}_\ell),\, \nonumber \\ &
z_{t_k(w,\boldsymbol{s}_\ell)}\,\eta_{4,1}(\boldsymbol{s}_\ell),\,
z_{t_k(w,\boldsymbol{s}_\ell)}\,\eta_{4,2}(\boldsymbol{s}_\ell)
\big)^\prime. \nonumber
\end{align}

The conditional distribution of $\boldsymbol{\vartheta}_\tau$ has the $8W$-dimensional Gaussian form
\[
\boldsymbol{\vartheta}_\tau \,\big|\, \{X_t(\boldsymbol{s})\}, \{\omega_t(\boldsymbol{s})\}, \boldsymbol{\Theta}_{-\boldsymbol{\vartheta_\tau}}
\sim \mbox{MVN}_{8W} (\boldsymbol{m}_\tau, \boldsymbol{V}_\tau),
\]
where $\boldsymbol{\Theta}_{-\boldsymbol{\vartheta}_\tau}$ contains all elements of $\boldsymbol{\Theta}$ except those in $\boldsymbol{\vartheta}_\tau$, and
\[
\boldsymbol{V}_\tau^{-1} = \boldsymbol{H}_\tau^\prime\boldsymbol{O}\boldsymbol{H}_\tau+\boldsymbol{B}_\tau^{-1}, \quad
\boldsymbol{m}_\tau = \boldsymbol{V}_\tau(\boldsymbol{H}_\tau^\prime(\boldsymbol{\varkappa}-\boldsymbol{O}\bm{H}_{\mbox{cov}}\bm{\beta}_{ \mbox{cov} })+
\boldsymbol{B}_\tau^{-1}\boldsymbol{\zeta}_\tau).
\]
Here, $\boldsymbol{\zeta}_\tau$ is the prior mean for $\boldsymbol{\vartheta}_\tau$ (zero in our case), and $\boldsymbol{B}_\tau^{-1}$ is the corresponding $8W \times 8W$ diagonal prior precision matrix for $\boldsymbol{\vartheta}_\tau$, with each diagonal entry set to $1/9$. The one-zero transitions in a tilded version of parameters follow similar reasoning.

\clearpage
\normalsize
\section{MCMC BYM+ Sampling Details}
\label{app:sampler}
\begingroup\spacingset{1.0}\footnotesize\setlength{\abovedisplayskip}{3pt}\setlength{\belowdisplayskip}{3pt}\setlength{\abovedisplayshortskip}{2pt}\setlength{\belowdisplayshortskip}{3pt}\setlength{\belowdisplayshortskip}{2pt}\setlength{\abovedisplayskip}{2pt}\setlength{\belowdisplayskip}{2pt}
\begin{algorithm}[H]
\caption{Gibbs sampler for the BYM+ model}
\label{alg:mcmc2}
\DontPrintSemicolon
\SetKwInOut{Input}{Input}\SetKwInOut{Output}{Output}
\SetKwProg{Fn}{Function}{}{}
\Input{Data $\{X_t(\boldsymbol{s})\}$; prior $\pi(\boldsymbol{\vartheta}_{\eta:\mbox{cov}},\tilde{\boldsymbol{\vartheta}}_{\eta:\mbox{cov}},\boldsymbol{\vartheta}_\tau,\tilde{\boldsymbol{\vartheta}}_\tau);$
iterations $\mathcal{I}$;\, burn-in $\mathcal{B}$;\, thinning $\mathcal{K}$.
}

\Output{Posterior draws $\left\{\boldsymbol{\vartheta}_{\eta:\mbox{cov}}^{(l)},
\tilde{\boldsymbol{\vartheta}}_{\eta:\mbox{cov}}^{(l)},
\boldsymbol{\vartheta}_\tau^{(l)},
\tilde{\boldsymbol{\vartheta}}_\tau^{(l)}\right\}$.}

\textbf{(0) Data Preprocessing}\;
Calculate the diagonal matrix $\boldsymbol{D}$ and adjacency matrix $\boldsymbol{A}$. \\
\textbf{(1) Initialization}\;
Set $\boldsymbol{\vartheta}_{\eta:\mbox{cov}}^{(0)} =
\tilde{\boldsymbol{\vartheta}}_{\eta:\mbox{cov}}^{(0)} =
(0,0,\ldots,0)_{9S+5}$, \quad $\boldsymbol{\vartheta}_\tau^{(0)} =
\tilde{\boldsymbol{\vartheta}}_\tau^{(0)} = (1,1,\ldots,1)_{8W}$. \\
\textbf{(2) Gibbs Sampler}\footnote{
Note that when sampling $\bm{\vartheta}_{\eta:\mbox{cov}}$ and $\tilde{\bm{\vartheta}}_{\eta:\mbox{cov}}$,
we use $\bm{H}_{\eta:\mbox{cov}}^{(l-1)}$ and $\tilde{\bm{H}}_{\eta:\mbox{cov}}^{(l-1)}$, since the design matrix associated with
$\{\eta_{i,j}(\boldsymbol{s})\}$ and $\{\tilde{\eta}_{i,j}(\boldsymbol{s})\}$ is constructed based on
$\{\tau_{i,j}(w)\}^{(l-1)}$ and $\{\tilde{\tau}_{i,j}(w)\}^{(l-1)}$ and has not yet been updated at iteration $l$.
In contrast, when sampling $\bm{\vartheta}_\tau$ and
$\tilde{\bm{\vartheta}}_\tau$, the design matrix
$\boldsymbol{H}_\tau^{(l)}$ is computed using the updated
$\{\eta_{i,j}(\boldsymbol{s})\}^{(l)}$ and $\{\tilde{\eta}_{i,j}(\boldsymbol{s})\}^{(l)}$.
} \\

\For{$l = 1$ \KwTo $\mathcal{I}$}{
  \textbullet\ Sample $\omega_t(\boldsymbol{s})^{(l)}$ from
  $\mathrm{PG}\!\left(1,\phi(\boldsymbol{s},\boldsymbol{\Theta}^{(l-1)}(\boldsymbol{s},t))\right)$\;%

  \textbullet\ Sample $\tilde{\omega}_t(\boldsymbol{s})^{(l)}$ from
  $\mathrm{PG}\!\left(1,\tilde{\phi}(\boldsymbol{s},\boldsymbol{\Theta}^{(l-1)}(\boldsymbol{s},t))\right)$\;%

  \textbullet\ Sample $\boldsymbol{\vartheta}_{\eta:\mbox{cov}}^{(l)}$ from
  $\mbox{MVN}_{9S+5}(\boldsymbol{m}_{\eta:\mbox{cov}}^{(l)},\boldsymbol{V}_{\eta:\mbox{cov}}^{(l)})$,%
  \nolinebreak[4]~where

  \[\begin{aligned}&
  \left(\boldsymbol{V}_{\eta:\mbox{cov}}^{(l)}\right)^{-1}=
  \left(\boldsymbol{H}_{\eta:\mbox{cov}}^{(l-1)}\right)^\prime\boldsymbol{O}^{(l)}\boldsymbol{H}_{\eta:\mbox{cov}}^{(l-1)}+\boldsymbol{B}_{\eta:\mbox{cov}}^{-1}, \\ &
  \boldsymbol{m}_{\eta:\mbox{cov}}^{(l)}=\boldsymbol{V}_{\eta:\mbox{cov}}^{(l)}\left[ \left(\boldsymbol{H}_{\eta:\mbox{cov}}^{(l-1)}\right)^{\prime}\boldsymbol{\varkappa}+\boldsymbol{B}_{\eta:\mbox{cov}}^{-1}\boldsymbol{\zeta}_{\eta:\mbox{cov}}\right]\end{aligned}\]%
  \;%

  \textbullet\ Sample $\tilde{\boldsymbol{\vartheta}}_{\eta:\mbox{cov}}^{(l)}$ from
  $\mbox{MVN}_{9S+5}(\tilde{\boldsymbol{m}}_{\eta:\mbox{cov}}^{(l)},\tilde{\boldsymbol{V}}_{\eta:\mbox{cov}}^{(l)})$,%
  \nolinebreak[4]~where

  \[\begin{aligned}&
  \left(\tilde{\boldsymbol{V}}_{\eta:\mbox{cov}}^{(l)}\right)^{-1}=
  \left(\tilde{\boldsymbol{H}}_{\eta:\mbox{cov}}^{(l-1)}\right)^\prime\tilde{\boldsymbol{O}}^{(l)}\tilde{\boldsymbol{H}}_{\eta:\mbox{cov}}^{(l-1)}+\tilde{\boldsymbol{B}}_{\eta:\mbox{cov}}^{-1},  \\ &
  \tilde{\boldsymbol{m}}_{\eta:\mbox{cov}}^{(l)}=\tilde{\boldsymbol{V}}_{\eta:\mbox{cov}}^{(l)}\left[ \left(\tilde{\boldsymbol{H}}_{\eta:\mbox{cov}}^{(l-1)}\right)^{\prime}\tilde{\boldsymbol{\varkappa}}+\tilde{\boldsymbol{B}}_{\eta:\mbox{cov}}^{-1}\tilde{\boldsymbol{\zeta}}_{\eta:\mbox{cov}}\right]\end{aligned}\]%
  \;%

  \textbullet\ Sample $\boldsymbol{\vartheta}_\tau^{(l)}$ from
  $\mbox{MVN}_{8W}(\boldsymbol{m}_\tau^{(l)},\boldsymbol{V}_\tau^{(l)})$,%
  \nolinebreak[4]~where

  \[\begin{aligned}&
  \left(\boldsymbol{V}_\tau^{(l)}\right)^{-1}=
\left(\boldsymbol{H}_{\tau}^{(l)}\right)^\prime\boldsymbol{O}^{(l)}\boldsymbol{H}_\tau^{(l)}+\boldsymbol{B}_\tau^{-1},  \\ &
  \boldsymbol{m}_\tau^{(l)}=\boldsymbol{V}_\tau^{(l)}\left[ \left(\boldsymbol{H}_\tau^{(l)}\right)^{\prime}(\boldsymbol{\varkappa}-\boldsymbol{O}^{(l)}\bm{H}_{\mbox{cov}}\bm{\beta}_{\mbox{cov}})+\boldsymbol{B}_\tau^{-1}\boldsymbol{\zeta}_\tau\right]\end{aligned}\]%
  \;%

  \textbullet\ Sample $\tilde{\boldsymbol{\vartheta}}_\tau^{(l)}$ from
  $\mbox{MVN}_{8W}(\tilde{\boldsymbol{m}}_\tau^{(l)},\tilde{\boldsymbol{V}}_\tau^{(l)})$,%
  \nolinebreak[4]~where

  \[\begin{aligned}&
  \left(\tilde{\boldsymbol{V}}_\tau^{(l)}\right)^{-1}=
  \left(\tilde{\boldsymbol{H}}_{\tau}^{(l)}\right)^\prime\tilde{\boldsymbol{O}}^{(l)}\tilde{\boldsymbol{H}}_\tau^{(l)}+\tilde{\boldsymbol{B}}_\tau^{-1},  \\ &
  \tilde{\boldsymbol{m}}_\tau^{(l)}=\tilde{\boldsymbol{V}}_\tau^{(l)}\left[ \left(\tilde{\boldsymbol{H}}_\tau^{(l)}\right)^{\prime}(\tilde{\boldsymbol{\varkappa}}-\tilde{\boldsymbol{O}}^{(l)}\tilde{\bm{H}}_{\mbox{cov}}\tilde{\bm{\beta}}_{\mbox{cov}})+\tilde{\boldsymbol{B}}_\tau^{-1}\tilde{\boldsymbol{\zeta}}_\tau\right]\end{aligned}\]%

  \textbf{(3) Store sample / thinning}\;
  If $l>\mathcal{B}$ and $(l-\mathcal{B}-1)\bmod \mathcal{K}=0$, store the sample $\left\{\boldsymbol{\vartheta}_{\eta:\mbox{cov}}^{(l)} ,
\tilde{\boldsymbol{\vartheta}}_{\eta:\mbox{cov}}^{(l)},
\boldsymbol{\vartheta}_\tau^{(l)},
\tilde{\boldsymbol{\vartheta}}_\tau^{(l)}\right\}$.\;
\Indm
}

\end{algorithm}
\endgroup

For BYM, remove the five covariate columns and their coefficients from each transition model in Algorithm~\ref{alg:mcmc2}, along with the corresponding rows and columns of the prior covariance matrices. Retain the $S$ cell-specific changepoint columns and their coefficients in each model. Thus the adjustment in each weekly update still includes the 1999 shift. All other sampling steps remain unchanged.

\spacingset{1.18}
\section{Convergence Diagnostics}
\label{app:diagnostics}

For each model we ran ten chains. After 10,000 burn-in iterations, we saved 5,000 draws per chain, starting with the first post-burn-in iteration and saving every other iteration thereafter. For the reported summaries we retained every 15th saved draw, starting with the first. This yielded 334 draws per chain and 3,340 draws per model.

\begin{figure}[htbp]
\centering
\includegraphics[width=1\linewidth]{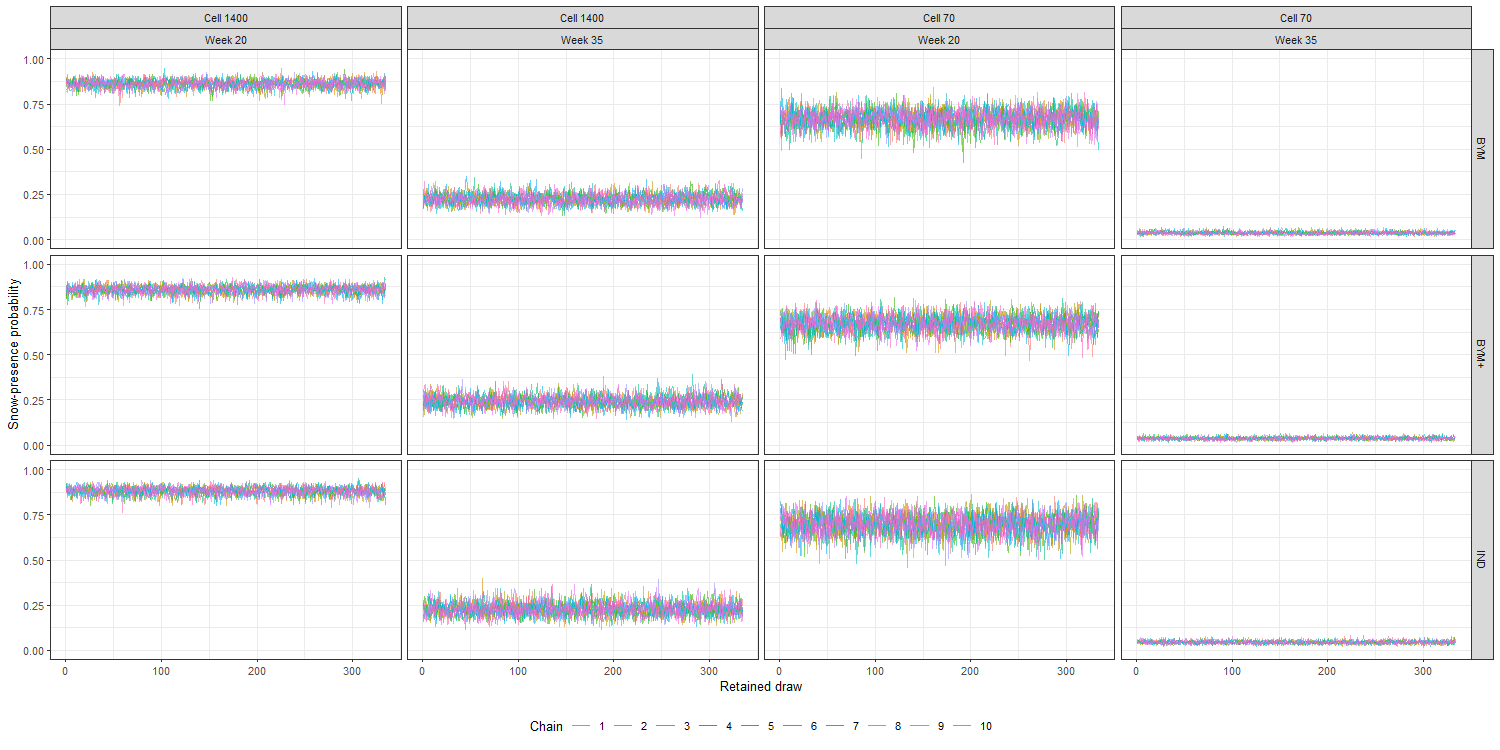}
\caption{Trace plots for the probability of snow presence at cells in Tibet and Idaho during week 20 and 35 in 1992.}
\label{fig:mcmc_example}
\end{figure}

\begin{figure}[htbp]
\centering
\includegraphics[width=1\linewidth]{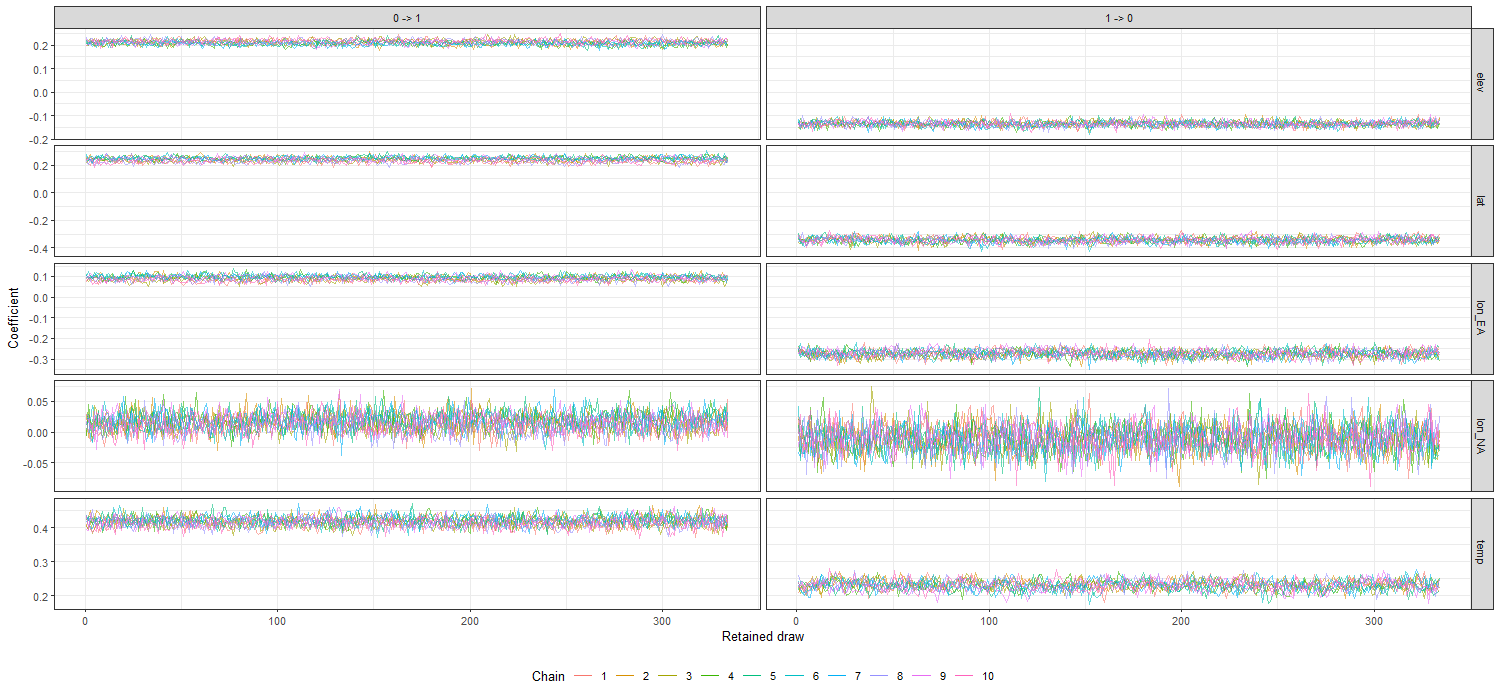}
\caption{MCMC trace plots for $\{\boldsymbol{\gamma}_k\}$ and $\{\tilde{\boldsymbol{\gamma}}_k\}$ in the BYM+ model.}
\label{fig:mcmc_plot_cov}
\end{figure}

To assess MCMC convergence, Figure \ref{fig:mcmc_example} shows posterior trace plots of estimated snow cover probabilities for all three model fits. Two cells are examined that have markedly different snow climatologies: one on the Tibetan Plateau, a dry low-latitude region in Northwestern China (cell $s=70$) with infrequent and highly variable snow presence, the other lying near Twin Falls, Idaho (cell $s=1400$), which is characterized by persistent winter snow cover, but regular strong seasonality. Weeks 20 and 35 of the 20th year are selected and represent roughly peak snow cover and spring ablation times in the cells. Figure \ref{fig:mcmc_plot_cov} displays trace plots of the covariate coefficients in the BYM+ model with covariates. These parameters are global and non-seasonal.  All trace plots in the figures show adequate mixing.

Finally, we assess MCMC convergence and sampling efficiency for the one-step-ahead conditional snow presence probabilities,
\[
P_{\boldsymbol{\Theta}} \left(X_t(\boldsymbol{s})=1 \mid X_{t-1}(\boldsymbol{s})\right),
\qquad t=2,\ldots,n,\quad \boldsymbol{s}\in\mathcal{S}.
\]
For each cell and target week, a rank-normalized split $\hat{R}$ and bulk effective sample size (ESS) are computed using the same 334 retained draws from each of the ten chains. For each cell, the temporal median of each diagnostic is taken across the 2,703 target weeks. Table~\ref{tab:diagnostics} reports the percentages of the 1,618 cells whose temporal median $\hat{R}$ is below 1.05, and whose temporal median bulk ESS exceeds 400 (classical thresholds from \cite{akivehtari} for good mixing).

The temporal median of $\hat{R}$ is below 1.05 for over 97\% of cells in all models. The percentages of cells  having temporal median bulk ESS scores above 400 are somewhat worse. For the BYM and BYM+ models, lower ESS scores cluster in cells and weeks with infrequent snow state transitions.  Here, the limited transition information hinders mixing and reduces sampling efficiency. Nevertheless, the $\hat{R}$ diagnostics are generally favorable.

\begin{table}[htbp]
\spacingset{1.12}\small\setlength{\tabcolsep}{5pt}
\centering
\begin{adjustbox}{max width=\linewidth}
\begin{tabular}{lcc}
\toprule
Model & Median $\hat{R}<1.05$ (\%) & Median bulk ESS $>400$ (\%) \\
\midrule
IND  & 98.58 & 93.20 \\
BYM  & 97.65 & 82.63 \\
BYM+ & 98.15 & 89.00 \\
\bottomrule
\end{tabular}
\end{adjustbox}
\caption{Cell-level summaries of our MCMC diagnostics for one-step-ahead conditional snow coverage probabilities. Diagnostics are computed for every cell and target week. The median of each diagnostic is computed for each cell over all times. Reported percentages are over all 1,618 cells using the aforementioned 1.05 and 400 thresholds.}
\label{tab:diagnostics}
\end{table}

\clearpage
\section{Computational Details}
\label{app:computation}

All computations were performed on a desktop workstation equipped with an Intel Core i9-12900K CPU (16 cores), 32 GB RAM, and an NVIDIA GeForce RTX 3080 GPU (10 GB VRAM), running a 64-bit Windows operating system. All models were implemented in Python. The BYM+ model required approximately 45 hours of wall-clock time to run, the BYM model required approximately 38 hours, and the IND model required approximately 20 hours.

\subsection*{Accompanying animation}
\phantomsection\label{app:film}
The 52 frames of \texttt{animation\_bym\_plus\_cp.gif} follow the snow season from August through July. Each frame compares snow cover probabilities for the same week in the last and first winter-centered years of the study under BYM+. Blue denotes an increase and red a decrease. The color scale saturates at $-0.25$ and $0.25$. The map shows the posterior mean change over the record, which equals 51 times the annualized weekly trend defined in Section~\ref{sec:results}.

\par\medskip
\spacingset{1.1}\normalsize
\phantomsection
\addcontentsline{toc}{section}{References}

\end{document}